\documentclass[12pt]{article}

\usepackage{newtxtext,newtxmath}
\usepackage{graphicx}

\usepackage[letterpaper,margin=1in]{geometry}

\renewenvironment{abstract}
	{\quotation}
	{\endquotation}

\date{}

\makeatletter
\renewcommand{\fnum@figure}{\textbf{Figure \thefigure}}
\renewcommand{\fnum@table}{\textbf{Table \thetable}}
\makeatother

\usepackage{scicite}

\usepackage{url}

\newcommand{\ev}{\hat{\mathbf e}}
\newcommand{\ep}{\hat{\mathbf e}^{\perp}}

\newcommand{\Fv}{\mathbf F}

\newcommand{\xv}{\mathbf x}

\def\scititle{
	Morphological control in a robophysical analog of aneuronal animals
}
\title{\bfseries \boldmath \scititle}

\author{
	Alexander Leffell$^{1}$,
	Manu Prakash$^{123}$$^\ast$
    \and
    \newline
	\small$^{1}$Department of Bioengineering, \small$^{2}$Department of Biology, \small$^{3}$Oceans\\ 
    Stanford University, Stanford, CA, USA.\\
    \and
    \newline
	\small$^\ast$Corresponding author. Email: manup@stanford.edu
}

\begin{document} 

% Insert the title and author list
\maketitle

% Abstract, in bold
% There are strict length limits, and not all formats have abstracts.
% Consult the journal instructions to authors for details.
% Do not cite any references in the abstract.
\begin{abstract} \bfseries \boldmath
Animals typically coordinate locomotion using neurons, yet early-diverging metazoans like placozoans achieve complex foraging and dispersal without neurons or muscles by coordinating millions of cilia through force-responsive reorientation. Because these organisms are difficult to perturb genetically—and many adjacent early evolutionary architectures are extinct—we developed Casterbot, a modular, untethered robophysical analog. Casterbot comprises 3D-printed motorized caster nodes with a passive rotational degree of freedom, coupled by passive elastic springs and driven open-loop with no on-board sensing or computation. Despite this minimal architecture, Casterbot exhibits coherent, placozoan-like collective modes—including flocking, rigid rotation, and traveling shear waves. Two node-level geometric parameters govern this behavior: caster trail ($l$) linearly sets the reorientation length, while lateral offset ($d$) selects orbit handedness in an elastic trap, matching parameter-free stability analysis. In a tetherless six-node ring, $l$ and $d$ act as independent control parameters that tune the balance of flocking, rotation, shear waves, and heterogeneous mobility. Notably, shear waves require a lateral offset—whose sign dictates travel direction—and peak in coherence at intermediate trail. Finally, Casterbot reliably escapes a simple cage, with node chirality enabling side-selective escape. These findings isolate the mechanical basis of aneuronal coordination and establish unit geometry as a design principle for sensor-free robotic collectives.
\end{abstract}

% The first paragraph of any Science paper does NOT have a heading
% Nor is it indented

\subsection*{Summary}
Tunable caster geometry programs collective locomotion, chiral waves, and gap escape in a sensor-free elastic robot.

\section*{Introduction}
Life began as single cells, each an agent of its own fate. With multicellularity came bodies, collectives of cells that require coordination towards a common goal. Although multi-cellularity evolved multiple times, the predominant solution metazoans found for the problem of coordination of large collectives is a neuromuscular system. In this architecture, labor is divided between muscle cells for actuation and neurons for long-range communication, control and computation~\cite{smith_novel_2014}. This architecture allows centralized control by dense networks of neurons in organs such as brains or nerve-nets. However, molecular clock estimates suggest animal bodies evolved up to $\sim$200 million years before the first neurons~\cite{dosreis_uncertainty_2015}. Coordination in the earliest animal bodies therefore probably relied on means other than a centralized controller. Understanding these ancient forms of coordination could reveal substrates for complex behavior that do not require neurons. This question bears directly at the heart of robotics and control: how much of the coordination of a many-bodied machine can be delegated to the body itself~\cite{muller_what_2017,ben_zion_morphological_2023}. Yet the fossil record from this era is sparse, because most lineages were soft-bodied and rarely preserved. Fortunately, the Placozoa, a rare early-divergent motile animals with neither neurons nor muscles, offer a glimpse into this moment in evolution (Fig.~\ref{fig:overview}, A and B) where complex behavior arise purely from ciliary and tissue coordination.

Placozoa are an early-diverging animal lineage~\cite{smith_novel_2014}. They are flat, millimeter-scale animals that lack both distinct organs and a fixed anterior-posterior locomotor axis~\cite{grell_placozoa_1991}. The organism consists of a three-layered sheet of cells: a dorsal layer, an interior layer of fiber cells and a ventral layer. Most cells in the external layers contain a basal body and are mono-ciliated, although cilia architecture and geometry varies distinctly between dorsal and ventral epithelium. In past work, we demonstrated that Placazoan epithelial cells are hyper-elastic and the organism can undergo extreme changes in aspect ratio as it navigates its environment~\cite{prakash_motility-induced_2021, armon_modeling_2021, armon_ultrafast_2018}. Cilia are among the oldest and most widespread organelles, and most organisms use them to move fluid, either to feed or to swim. Placozoans instead walk with them: the cilia of the ventral epithelium adhere to the substrate, so that each acts as a leg rather than a paddle~\cite{bull_excitable_2021}. The direction of this stroke is not fixed. Forces transmitted through the elastic tissue reorient the basal body of each cilium and with it the direction in which the cilium pushes~\cite{bull_ciliary_2021}. Additionally, it is thought that the asymmetry of the cilia's internal structure can cause it to twist, introducing a microscale chirality~\cite{hilfinger_chirality_2008}.

Previous work from our group has proposed that although there is a neuro-peptide based chemical control ~\cite{varoqueaux_high_2018}, much of placozoan locomotor behavior can be described as an emergent consequence of the interactions of neighboring cilia mediated by elasticity~\cite{bull_ciliary_2021} of the epithelium. In this sense a placozoan can be thought of as a mechanical brain, where the functions normally controlled by a neuromuscular system emerge from the collective dynamics of elasticity-mediated, force-responsive ciliary reorientation. Despite the lack of a nervous system, the animal is capable of coordinating the motion of millions of cilia across its body. Recently, our lab also demonstrated that placozoans are capable of complex behaviors such as sensitive thermotaxis~\cite{zhong_thermotaxis_2023} and active unfolding~\cite{brannon_creases_2026,brannon_cilia-driven_2025}. Placozoans are only beginning to be developed as a model organism, however, existing tools for genetic or drug based perturbation remain limited, which constrains many of the more fundamental questions about origins of behavior, degree of complexity and higher levels of behavioral control that can be asked utilizing the living organism directly.

Active matter physics offers an alternative framework via a robophysical approach to the above questions. Its defining feature is that energy is consumed locally, by each constituent, which drives the material out of equilibrium from within~\cite{marchetti_hydrodynamics_2013}. The field began with flocks and swarms of self-propelled agents~\cite{vicsek_novel_1995} and has since extended to active solids, in which self-propelled units are bound together by elastic links. In polar active solids, each unit pushes along its own direction, and that direction responds to the elastic forces the unit experiences~\cite{baconnier_self-aligning_2025}. This feedback alone can produce collective motion without any explicit alignment between neighbors~\cite{ferrante_elasticity-based_2013}, selective and collective actuation of the solid's deformation modes~\cite{baconnier_selective_2022}, and rigid-body motion and shape-changing mechanisms~\cite{hernandez-lopez_model_2024}. In this respect, a placozoan, with force-responsive cilia embedded in an elastic sheet, is a polar active solid of this kind~\cite{bull_ciliary_2021}, and we use this framework to ask how behavioral control arises from distinct geometrical and active parameters tied to the mechanics of its body.

Existing physical active solids do not capture two features of placozoan cilia that we expect to matter. In most implementations, the coupling between load and propulsion direction is fixed by the construction of the unit rather than exposed as a design parameter, and the units are mirror symmetric. In contrast, ciliary strokes are known to be chiral in nature. Our starting point for a robophysical analogy of a ciliated cell walking on a substrate is a motorized caster wheel (Fig.~\ref{fig:overview}, C and G, and movie~S1). Both exert a polarized force whose direction is set by the forces acting at their base~\cite{bull_ciliary_2021,leria_fast_2026}. This strong coupling between orientation of ciliary stroke and overall forces exerted by the rest of the body on the base is at the heart of coherent flocking in this class of active solids. In a caster, the trail, the distance by which the wheel's contact point lags its swivel axis, sets how strongly those forces reorient the wheel, and driving the wheel with a motor makes the unit active. To capture the chirality of the ciliary stroke, we add a second, lateral offset perpendicular to the trail, which gives the unit's response a handedness. No node can sense, compute, or steer independently: apart from a remote on--off switch it carries no control electronics, its motor receives a constant command, and its caster swivels only in response to collective forces on its base. Connecting such nodes with springs produces a modular mobile robot, the Casterbot, that reproduces the core mechanics of a placozoan, in the tradition of robophysical models that use robots to study the physics of movement~\cite{aguilar_review_2016}. In that respect Casterbot is completely brainless. But as we demonstrate in multiple examples throughout our work, emergent coordination enables coherent and persistent behavior that feels very much designed to solve particular tasks at hand. 
 
Here we show that Casterbot is capable of multiple complex behavior as an embodied robot where sensing, actuation and computing are one and the same. We introduce an architecture where every node has a specific chirality and nodes can be connected in multiple lattice configurations to give rise to a a remarkable variety of robophysical models. In current work, the two printed offsets set the Casterbot's behavior from the scale of a single unit to its interactions with its surroundings. The trail sets the distance over which a caster realigns with an imposed displacement, and the lateral offset selects the handedness of a single node's orbit in an elastic trap. In a freely moving six-node ring, the two offsets together set the mix of four collective behaviors (flocking, rigid rotation, a traveling shear wave, and heterogeneous motion), and the trail sets how quickly the ring recovers its alignment after striking a wall. Shear waves require a lateral offset, and their direction of travel reverses with its sign. Finally, we challenge the Casterbot to escape through a gap narrower than its resting body, and find that the trail controls how often it escapes while the lateral offset selects the side of the enclosure from which it can escape. Throughout, the motors run open loop; what changes the behavior is the geometry of the body(Fig.~\ref{fig:sup_hardware}).
\section*{Results}
\subsection*{Casterbot as a spring network of motorized casters}
\begin{figure} % Do NOT use \begin{figure*}
	\centering
	\includegraphics[width=1\textwidth]{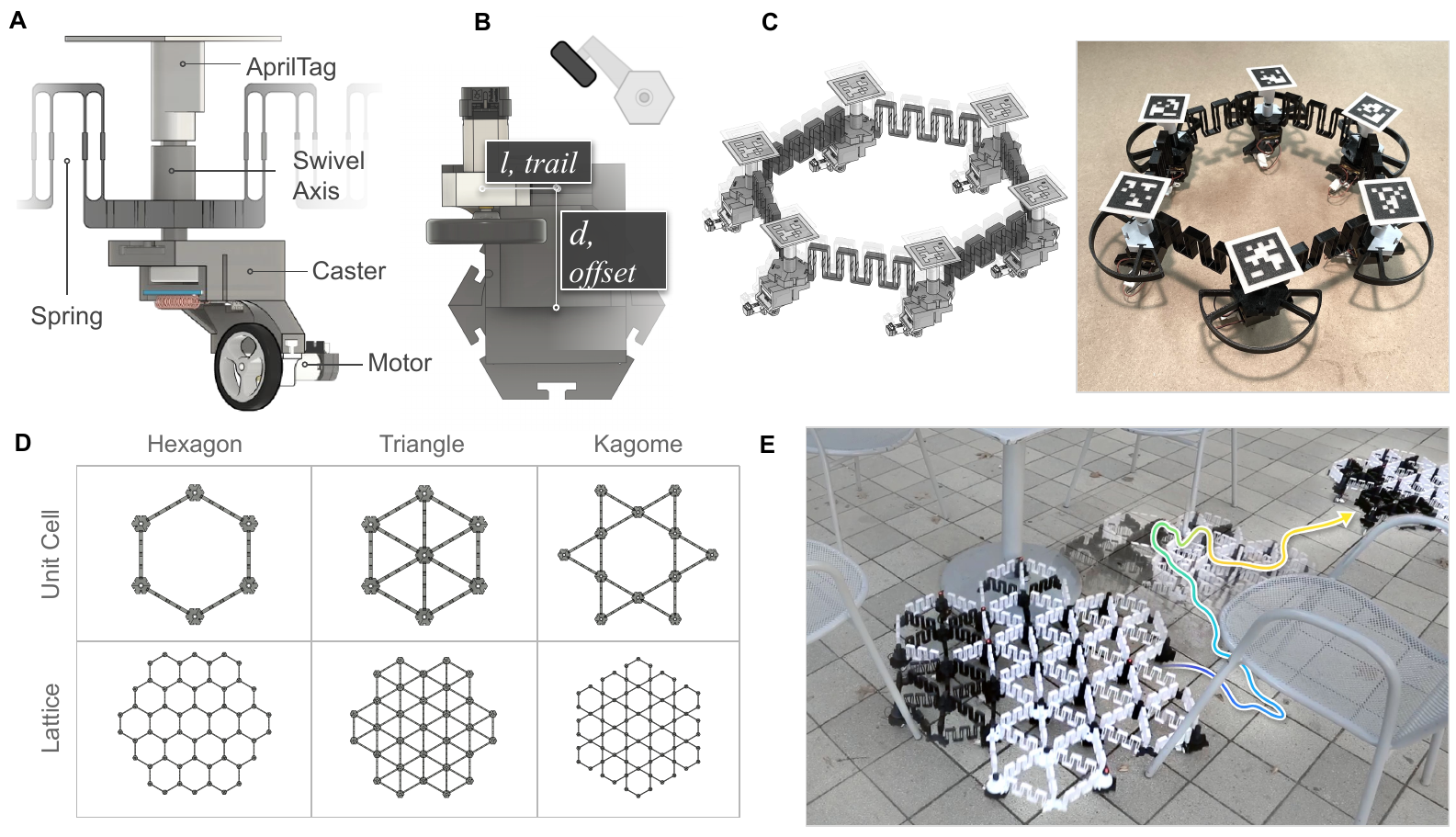} %
	\caption{\textbf{Casterbot hardware.}
    (\textbf{A}) Side view of a node. The springs attach to the node's hexagonal base. Below the base, the caster turns freely about the swivel axis and carries a wheel driven by a geared motor at a fixed command. The AprilTag on top turns with the caster, so overhead tracking gives both the node's position and its caster heading. (\textbf{B}) The two printed offsets that set how a node responds to force. The trail $l$ is the distance by which the wheel's contact point lags the swivel axis along the heading; it is the lever arm through which forces across the heading turn the caster. The lateral offset $d$ displaces the contact point perpendicular to the heading; it is the lever arm through which forces along the heading turn the caster, and it gives the node a handedness. Detents set $l$ in 5-mm steps from 0 to 25~mm and $d$ to 0, 6.43, 12.9 or 19.3~mm, and a mirrored caster reverses the sign of $d$. Inset, the caster seen from above. (\textbf{C}) The six-node ring studied here: rendering (left) and photograph (right). Neighboring nodes are 153~mm apart at rest. (\textbf{D}) Because the bases are hexagonal, the same nodes and springs assemble into other networks: hexagonal, triangular and kagome unit cells (top) and lattices (bottom). (\textbf{E}) A large Casterbot lattice navigates a complex environment. }
	\label{fig:diagram} % give each figure a logical label name
\end{figure}

In it's simplest form, the Casterbot is a spring-connected network of motorized caster wheels. The swivel axis of node $i$ sits at position $\xv_i$, and its wheel rolls along the heading $\gamma_i$, with unit vectors $\ev_i=(\cos\gamma_i,\sin\gamma_i)$ and $\ev_i^{\perp}=(-\sin\gamma_i,\cos\gamma_i)$. In a conventional caster, the wheel's contact point trails the swivel axis by a distance $l$, which is the lever arm through which forces perpendicular to the heading turn the caster. We add a lateral offset $d$, perpendicular to the trail, so that the contact point sits at $\mathbf{C}_i=\xv_i-l\,\ev_i+d\,\ev_i^{\perp}$ (Fig.~\ref{fig:diagram}B). The lateral offset is the lever arm through which forces \emph{along} the heading turn the caster. Offset-mediated conversion of elastic forces into orientation changes has a precedent in models of agents whose springs attach away from their centers of rotation~\cite{lin_orderdisorder_2021}. Assuming that the wheel rolls without slipping, each node obeys a simple dynamic form
\begin{equation}
	\dot\xv_i = \left(v_0 + \mu F_{\parallel,i}\right)\ev_i + \dot\gamma_i\,( l\,\ep_i + d\,\ev_i )
	\label{eq:pos} 
\end{equation}
\begin{equation}
	I\ddot\gamma_i = l\,F_{\perp,i} + d\,F_{\parallel,i} - \beta\,\dot\gamma_i,
	\label{eq:head} 
\end{equation}

Here, $v_0$ is the intrinsic velocity of the node due to motor torque, $\mu$ is its linear mobility, and $F_{\perp,i}=\Fv_i\cdot\ep_i$ and $F_{\parallel,i}=\Fv_i\cdot\ev_i$ are the components of the spring force $\Fv_i$ acting on node $i$ perpendicular and parallel to its heading. The rotational inertia and damping about the swivel axis are $I$ and $\beta$. The first term of Eq.~\ref{eq:pos} is the rolling of the contact point along the heading; the second is the motion of the swivel axis as the caster turns about its contact point.
Although the motors are driven electronically, every motor receives the same fixed pulse-width modulation (PWM) command throughout all experiments, so no electronic feedback is used for coordination - which arises as an emergent property of the system.
 
The Casterbot is designed to be scalable and extensible (Fig.~\ref{fig:diagram}; see details in Materials and Methods). Most components are 3D printed, allowing rapid prototyping and implementation of new ideas rapidly. The core unit that gets repeated is a motorized caster wheel. The caster frame houses the battery, remote motor on/off switch circuitry and mechanical channels for tuning both the trail and lateral offsets. The mini geared motor and wheel (32-mm diameter) are mounted in a flexible nylon bracket that mates into the frame with detents that set the trail in increments of 5~mm, giving a range of 0 to 25~mm. A post with detents connects the frame to the unit's base and sets the lateral offset in increments of about 6.43~mm, giving a range of 0 to 19.3~mm. Every node has a specific chirality based on the value of $d$. Thus a mirrored caster has the opposite sign of $d$. The base of each unit is a hexagon, which allows the units to be assembled in a range of topologies, such as hexagonal, triangular and kagome lattices(Fig.~\ref{fig:diagram}D). The 3D-printed springs (153~mm between node centers at rest) have a parallel-linkage architecture, which gives low in-plane stiffness while resisting out-of-plane deformation to ensure planarity. Each node also has a 3D-printed bumper that protects the caster motor and gives the node an effective radius of 64~mm. We study in greater detail a six-node ring Casterbot, a small deformable network that already expresses a range of collective behaviors in it's simplest form.
\subsection*{The trail sets the reorientation length of a caster}
A caster self-aligns with imposed displacements, a property it shares with the units of other active solids~\cite{baconnier_selective_2022,hernandez-lopez_model_2024}; what makes it useful here is that the realignment distance is tunable. With the motor turned off, a caster pushed along a straight line obeys the kinematic law 
\begin{equation}
	\frac{d\gamma}{ds} = \frac{-\sin\gamma}{l}
	\label{eq:kin} 
\end{equation}
where \(\gamma\) is the heading relative to the direction of travel and \(s\) the distance traveled by the swivel axis. Trailing (\(\gamma=0\)) is stable and leading (\(\gamma=\pi\)) is unstable, so a caster pushed backwards flips. We define the reorientation length $l_r$ as the distance over which $|\gamma|$ decreases from $0.9\pi$ to $0.1\pi$. For a finite trail, integrating Eq.~\ref{eq:kin} gives
\[
  l_r^{\mathrm{ideal}}=2l\ln\!\left[\cot(0.05\pi)\right]\simeq3.69\,l.
\]
At \(l=0\) the caster relation is degenerate and the caster is unable to reorient.
We tested this model by mounting a single passive caster on a linear rail and moving its base back and forth by hand while recording heading against displacement (Materials and Methods). We recorded one run per trail, all with \(d=0\), and split each into 26 to 32 strokes between reversals. With $l=0$, a wheel set perpendicular to the rail slid rather than turned (Fig.~\ref{fig:1n1d}B). For $l=5$ to 25~mm, the reorientation length grew linearly with trail (Fig.~\ref{fig:1n1d}C). The fitted slope, 3.5, is close to the kinematic value of 3.69, but the fit also carries an offset of 26~mm that the ideal expression does not contain, so at $l=5$~mm the fitted length (44~mm) is more than twice the ideal value (18~mm). Potential non-idealities contributing to the offset include wheel width and friction which is not modeled here. The trail thus sets how far a node must be displaced before its propulsion follows: a short trail realigns after small displacements, whereas a long trail responds only to larger ones.

\subsection*{A single chiral active node trapped in an energy well}

A self-aligning active particle in a harmonic trap composed of simple elastic springs can come to rest or orbit the trap center~\cite{dauchot_dynamics_2019}. To understand the dynamics of a single motorized caster wheel in an energy trap, we affixed one by its base in an elastic potential well formed by 3D printed springs (Fig.~\ref{fig:1n2d}, A and B). Next, we generate a phase portrait by applying a fixed command to the motor (PWM 250 of 255) and releasing the node from a range of initial conditions (n=34 to 42 releases per condition). At a given drive the node settles into a sustained orbit, in which it circled the trap center while its heading held a fixed angle to the restoring force. Releases from different initial conditions converged onto this orbit, which appears as an attracting band when heading is plotted against position (Fig.~\ref{fig:1n2d}, D to F). Because the plot projects a higher-dimensional phase space onto two variables, trajectories can cross; the portraits establish an attractor but not its full basin. Larger trails produced larger and slightly faster orbits: from \(l=10\) to 25~mm the radius grew by about half, whereas the frequency rose by about 12\% and saturated above $l\approx20$~mm (Fig.~\ref{fig:1n2d}C).
Because a node with $d=0$ is mirror symmetric, the sense of its orbit was chosen at release: trajectories settled onto both clockwise and counterclockwise orbits (Fig.~\ref{fig:1n2d}E and movie~S2). A lateral offset breaks this symmetry. When $d\neq0$, the thrust no longer acts through the swivel axis, and at $|d|=19.3$~mm the orbits took a single sense (chirality), set by the sign of $d$ (Fig.~\ref{fig:1n2d}, D and F). Transients were not strictly signed: a node could briefly counter-rotate before switching to that sense or stalling against internal friction.
 
To understand these states, we analyzed Eqs.~\ref{eq:pos}--\ref{eq:head} for a single node in a harmonic trap (see supplementary text for more details). Because the trap is rotationally symmetric, the dynamics reduce to three variables in the caster's frame, and two results follow without reference to parameter values. First, in the stationary state the caster points away from the trap center, so the spring load pushes against its heading. A caster loaded this way tends to flip, like one pushed backward. The reason it holds this orientation is that turning the caster carries its swivel sideways, which swings the spring force around with it. This correction wins only while the stall displacement, the spring displacement at which the spring force equals the motor's stall force, is shorter than the trail; beyond that, the node begins to circle. The orbit appears at the radius of the stationary state with a rotation rate that grows from zero, and it requires neither inertia nor a particular level of damping. Second, orbits of both senses exist for any lateral offset. The offset selects between them by making their basins of attraction unequal and, sufficiently far above threshold, by destabilizing the orbit whose sense opposes it. These results are consistent with what we observed: orbits of both senses at $d=0$, a single sense at large $d$, and transients that briefly counter-rotate, as expected for trajectories that pass near an orbit that is unstable or has a small basin. The model further predicts that the drive needed to start orbiting grows in proportion to the trail and does not depend on $d$, and that both senses can coexist at small $d$ near threshold.

\subsection*{Both offsets set the behavioral mix of a six-node Casterbot ring}
In active solids, elastic interactions can organize collective translation and rotation without direct alignment of neighboring headings~\cite{ferrante_elasticity-based_2013}; the available rigid-body and deformation modes constrain collective motion~\cite{hernandez-lopez_model_2024}.

We placed the six-node ring in a 1.22-m (4-ft) square arena with a medium-density fiberboard floor and walls and let it move freely for 60~s at a fixed motor command. We swept both offsets over a 4~$\times$~4 grid of detent positions ($l=5$--20~mm, $d=0$--19.3~mm), with 10 or 11 trials per combination (Materials and Methods).
 
To classify behavior, we separated how the ring moves as a whole from how it changes shape. In each frame we removed the ring's rigid translation and rotation and projected the remaining deformation onto the normal modes of the hexagonal spring network, regularized with a weak bending stiffness. These modes group by symmetry into breathing, egg-shaped, shear, and triangular patterns (fig.~\ref{fig:sup_modes}). Splitting the kinetic energy among translation, rotation, the softest shear mode pair, and all other deformations gives each behavior a distinct signature: flocks carry their energy in translation, rotors in rotation, and shear waves in the shear pair (fig.~\ref{fig:sup_energy}). We call frames that fit none of these heterogeneous. A single threshold on these energy shares separated the four behaviors. Varying it by $\pm20\%$ changed the fraction of time in a behavior by a median of less than 0.01 and by at most 0.27, and changed the dominant behavior in only 2 of the 16 combinations of offsets, both at $l=5$~mm (table~\ref{tab:classifier_sensitivity}).
 
Body geometry shifted the mix of these behaviors rather than fixing a single outcome (Fig.~\ref{fig:behavioral_states}B and movie~S3). Without a lateral offset, the trail selected between flocking and rotation: at $d=0$, the mean fraction of time spent flocking rose from 0.15 at $l=5$~mm to 0.80 at $l=20$~mm (Spearman $\rho=0.52$, $P=0.0004$), and the mean fraction spent rotating fell from 0.66 to 0.19 ($\rho=-0.47$, $P=0.002$; Fig.~\ref{fig:behavioral_states}C). Once the ring entered the rotor state it tended to stay there: at $d=0$, 19 of 26 rotor episodes were still in progress at the end of their trial, and rotors at $d=0$ were left less often than any other behavior (fig.~\ref{fig:sup_persistence}). Heterogeneous motion was largely confined to short trails. Shear waves appeared only when $d\neq0$, as we examine below.
The two offsets do not act through their ratio. At $d=0$, the ratio $d/l$ is zero for every trail, yet the ring ranged from mostly rotating to mostly flocking (Fig.~\ref{fig:behavioral_states}C). Likewise, the three combinations with $d/l\approx1.3$ ($l=5$, 10 and 15~mm) produced different mixes of behavior (Fig.~\ref{fig:behavioral_states}B). The trail and the lateral offset are therefore two distinct morphological control parameters. 

\subsection*{Longer trails speed recovery from wall collisions}
Many transitions between behaviors occurred at the arena walls, so we asked how geometry shapes the response to a collision. Collisions are a simple and natural way to inject or remove order from a collective system. For every collision made by a flocking ring Casterbot, we measured the time until it had re-formed a flock moving away from the wall (Materials and Methods). Recovery depended strongly on trail (Fig.~\ref{fig:behavioral_states}D). Within 1~s of contact, 94\% of collisions at $l=20$~mm had re-formed a flock, compared with 30\% at $l=5$~mm; after 5~s, the fractions were 99\% and 43\%. The re-flock time fell with increasing trail (Spearman $\rho=-0.76$ across trials, $P<10^{-25}$) but did not depend on the lateral offset ($\rho=-0.05$).
 
The mechanical rebound was the same at every trail: the center of mass reversed within about 0.3~s. What differed was the headings. At short trail the casters lost far more of their alignment on impact (lowest alignment 0.19, versus 0.67 at $l=20$~mm), so the difference lies in how quickly the headings reorganize after an impact rather than in the impact itself. This matches the single-node measurements, in which a short trail lets a small displacement of the base swing the caster through a large angle.
 
\subsection*{Shear waves require a lateral offset and follow its sign}
 
Self-aligning active solids with reciprocal elastic coupling can condense their dynamics onto a selected pair of deformation modes, in which the deformation circulates around the solid. In those systems the direction of circulation is selected spontaneously~\cite{baconnier_selective_2022}, and a global polarizing field can bias it~\cite{baconnier_reentrant_2025}.
 
In the ring, shear waves appeared only with a lateral offset: they occurred at $d=12.9$~mm and predominantly at $d=19.3$~mm, and never at $d=0$ or $d=6.43$~mm (Fig.~\ref{fig:behavioral_states}B). In this state the ring's deformation is concentrated in the shear mode pair, whose amplitudes ($Q_1,Q_2$) trace a circle (Fig.~\ref{fig:strain_wave}B): the deformation travels around the ring rather than oscillating in place. Each node traces a small loop (Fig.~\ref{fig:behavioral_states}A), and the caster headings rotate continuously with a fixed phase step from one node to the next, $2\pi q^\ast/6$ with twist number $|q^\ast|=1$ (one full turn of heading around the ring), so that a twist in the headings travels around the ring together with the bond-angle deviations (Fig.~\ref{fig:strain_wave}A). The handedness built into each node thus sets the handedness of the collective wave. Reversing the sign of $d$ reversed the direction of travel. At $l=10$~mm, the circulation $\Lambda$ of the shear pair (Materials and Methods), averaged over each run, was negative in all 11 runs with the standard caster ($-0.86$ to $-0.98$) and positive in all 11 runs with the mirrored caster ($+0.60$ to $+0.84$; 5 of them in the shear-wave state), and the coherent caster spin changed sign with it, from about $-14$ to $+14$~rad\,s$^{-1}$ (Fig.~\ref{fig:strain_wave}E).

A lateral offset is necessary for shear waves but not sufficient for coherent ones. At $d=19.3$~mm and $l=10$~mm, the heading twist and the shear wave stayed phase locked for the whole run, whereas at $l=5$~mm they repeatedly slipped, accumulating about 19 turns of relative phase in under a minute (Fig.~\ref{fig:strain_wave}C). The heading autocorrelation shows the same contrast: at $l=10$~mm its magnitude stayed above 0.9 over 3~s of lag, whereas at $l=5$~mm it fell below 0.2 within 1~s (Fig.~\ref{fig:strain_wave}D). Across all runs at $d=19.3$~mm, coherence was highest at $l=10$~mm, lower at $l=5$ and 15~mm, and absent at $l=20$~mm, where the ring did not form waves (Fig.~\ref{fig:strain_wave}E). With the mirrored caster at $l=10$~mm, the ring made fewer coherent turns than with the standard caster (Fig.~\ref{fig:strain_wave}E). Configurations with similar caster spin can have very different coherent lifetimes. Therefore, persistent local rotation does not by itself imply a coherent collective wave.

\subsection*{Longer trails help the ring escape through a narrow gap}
 
Finally, we asked how these mechanics shape the response to an escape task. We placed the 6 node ring Casterbot in an enclosure with a single 200-mm gap in one wall, next to a corner. The undeformed ring is wider than this gap: the distance across its flats, between node centers, is $\sqrt3\,s_0\approx265$~mm before the bumpers are added, so escape requires the body to deform. So that each trial tested passage through the gap rather than the search for it, every trial started with the ring flocking toward the wall containing the gap. The motors ran at a fixed command for at most 30~s, and a trial counted as an escape when every node had crossed the gap.
 
With $d=0$, the fraction of trials in which the ring escaped rose steeply with trail, from 1 of 10 at $l=5$~mm and 2 of 10 at $l=10$~mm to 9 of 11 at $l=15$~mm and 10 of 10 at $l=20$ and 25~mm (Fig.~\ref{fig:escape}B). Failed trials ended either stuck against the wall or in the rotor state. Successful escapes followed a stereotyped sequence (Fig.~\ref{fig:escape}A and movie~S4): once the ring met the gap, it passed through one node at a time, rolling and squeezing out, with a median passage time of 1.8~s from the first node out to the last. During passage the body rotated at up to about 2~rad\,s$^{-1}$ (Fig.~\ref{fig:escape}E) and stretched to a peak aspect ratio of 2.05 (median over 32 escapes; range 1.9 to 2.8), then relaxed to a nearly regular hexagon after exit (median 1.13; Fig.~\ref{fig:escape}D); the deformation needed to pass was reversible.
 
Chirality added a directional preference. With $d\neq0$, the overall escape fraction decreased, but escape now depended on which side of the enclosure the gap was on: the Casterbot, with $l=20$~mm, escaped only when the gap lay on the side matching the rotation direction set by the sign of $d$ (8 of 20 trials, pooled over the two mirror-image conditions) and never with the gap on the opposite side (0 of 20; Fisher's exact test, $P=0.003$), where it instead settled into the rotor state (Fig.~\ref{fig:escape}C and movie~S4). Escape is thus a reorganization triggered by contact with the environment, and the geometry of each node sets how the body responds to that contact.

\section*{Discussion}
 
We have shown that the Casterbot, a robot with no sensing, no computation, and fixed motor command, can be moved among qualitatively different behaviors by changing only the geometry of its units. A single caster is a mechanical unit with adjustable feedback: its trail sets the distance over which it realigns, and the lateral offset we add selects the handedness of its orbit in an elastic trap. In a six-node ring, the same two parameters set the distribution of collective behaviors, including shear waves whose direction follows the built-in chirality, and they set how the ring recovers from collisions and escapes confinement. One theme runs through these results. The geometry of each node sets how the body responds to load and to contact, and that response produces the behavior.
 
\begin{figure} % Do NOT use \begin{figure*}
	\centering
	\includegraphics[width=1\textwidth]{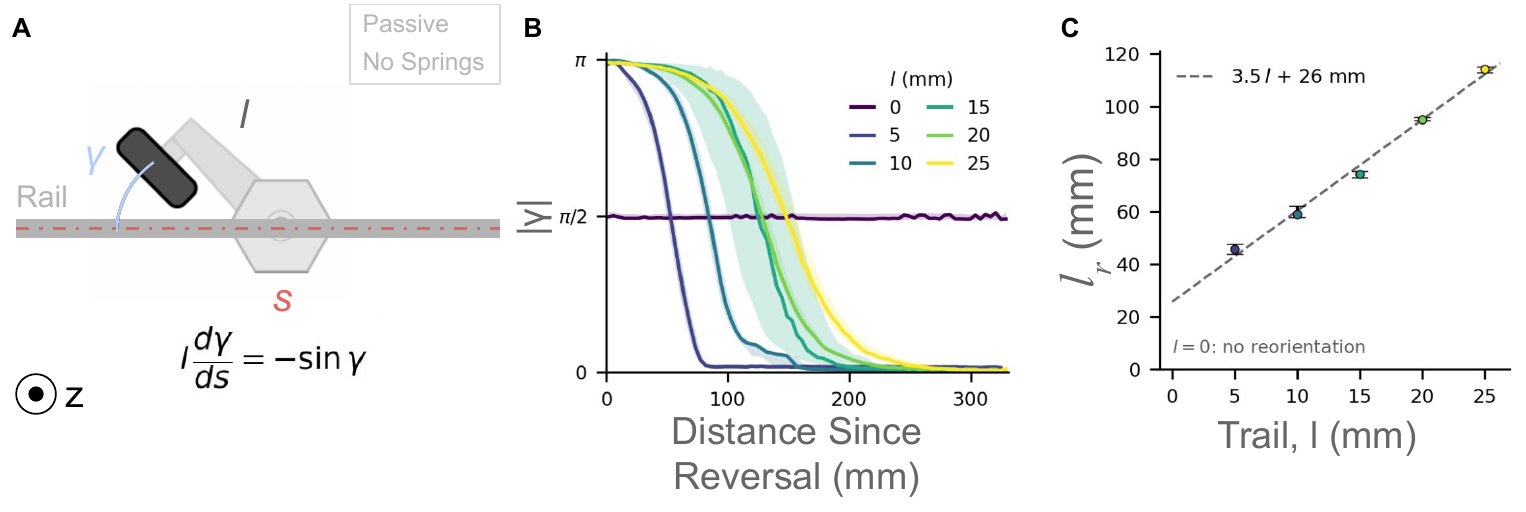} 
    \caption{\textbf{The trail sets the distance over which a caster realigns.}
    (\textbf{A}) Rail experiment. A single passive node (motor off, no springs) is mounted by its base on a linear rail and pushed back and forth by hand. The heading $\gamma$ is the angle of the wheel from the direction of travel, $s$ is the distance traveled by the swivel axis and $l$ is the trail. Below, the no-slip kinematic law (Eq.~\ref{eq:kin}): trailing ($\gamma=0$) is stable and leading ($\gamma=\pi$) is unstable, so a caster that is pushed backward flips around. (\textbf{B}) Misalignment $|\gamma|$ versus distance traveled since a reversal of the motion, for trails $l=0$ to 25~mm (all with $d=0$). Each reversal leaves the caster leading, near $|\gamma|=\pi$. Lines, median over the 26 to 32 strokes of one recording per trail; shading, interquartile range. With $l=0$ the wheel, set perpendicular to the rail ($|\gamma|=\pi/2$), slides without turning. (\textbf{C}) Reorientation length $l_r$, the distance over which $|\gamma|$ falls from $0.9\pi$ to $0.1\pi$, versus trail $l$. Points, median $\pm$ interquartile range over strokes; dashed line, linear fit ($l_r=3.5\,l+26$~mm), whose slope is close to the no-slip value of $3.69$. A short trail realigns the caster after a short displacement.}
	\label{fig:1n1d} % give each figure a logical label name
\end{figure}

The two offsets enter the dynamics as lever arms. For a load of magnitude $F$ applied in direction $\theta$, Eq.~\ref{eq:head} gives a turning torque
\begin{equation}
\tau=l\,F_\perp+d\,F_\parallel=F\sqrt{l^2+d^2}\,\sin(\theta-\gamma+\alpha),\qquad \alpha=\mathrm{atan2}(d,l).
\label{eq:torque}
\end{equation}
The trail couples transverse load to turning while preserving reflection symmetry: reversing the transverse load reverses the torque. A longitudinal load is unchanged by reflection about the heading, so converting it into torque requires the handedness supplied by the lateral offset. Under a fixed load, a caster therefore settles at a heading displaced from the load direction by the signed angle $\alpha$, which biases the response without by itself producing rotation. In the network the load is not fixed. It evolves as nodes move and deform their springs, closing a feedback loop between elastic load, heading, and propulsion. Within this loop the trail steers propulsion in response to transverse load, whereas the lateral offset also lets loads that assist or resist rolling redirect it; near an aligned state, this couples longitudinal elastic loading directly to transverse active forcing. Because both components are defined relative to each node's own heading, a single collective deformation can engage both channels, and the channels do not map separately onto compression and shear modes. Equation~\ref{eq:torque} also shows why the offsets cannot be collapsed to a ratio. The angle $\alpha$ depends only on $d/l$ and sets the direction of the bias, but the lever arm $\sqrt{l^2+d^2}$ and the reorientation length, which grows with $l$ (Fig.~\ref{fig:1n1d}C), set how strongly and over what distance a node responds.
 
The reorientation length offers a natural way to read the effects of the trail. From the fitted relation (Fig.~\ref{fig:1n1d}C), a caster with $l=5$~mm realigns over about 44~mm, under a third of the 153-mm spacing between nodes, whereas one with $l=20$~mm realigns over about 96~mm, nearly two thirds of it. Short-trail casters therefore respond to deformations much smaller than the spacing between nodes, so a collision that dents the ring can scramble their headings, consistent with the larger loss of alignment we measured at short trail. Long-trail casters respond only to displacements comparable to the node spacing and keep their collective heading through the same impact. We hypothesize that the ratio of reorientation length to node spacing, rather than the trail alone, controls the balance between flocking and rotation and the speed of recovery after collisions. Testing this would require changing the spring length at fixed trail.
 
Chirality has been used to tune collective states in simulated chiral active crystals with self-alignment~\cite{musacchio_circling_2026} and in robotic active matter with odd interactions~\cite{bo_three_2026}. Our system adds a chiral heading response coupled to longitudinal mechanical load, built into each unit, and its results separate three properties that are often discussed together: a preferred local turning direction, a preferred direction of collective propagation, and sustained collective coherence. The first two track the sign of $d$ wherever a chiral state forms, since a single node orbits and a shear wave travels in the sense selected by $d$. The third does not: at $d=19.3$~mm, coherence was high at $l=10$~mm, weaker at shorter trail, and absent at the longest trail, where the ring did not form waves. Handedness can thus be prescribed by geometry, whereas coherence remains a property of the full network dynamics. This distinguishes the mechanism from the two routes to collective handedness reported previously in self-aligning active solids: spontaneous symmetry breaking, in which the direction varies from trial to trial~\cite{baconnier_selective_2022,hernandez-lopez_model_2024}, and a global polarizing field applied to the whole solid~\cite{baconnier_reentrant_2025}. Here the bias is local, structural, and fixed at assembly. It also differs from odd elasticity~\cite{scheibner_odd_2020}, in which non-reciprocity is built into the elastic interactions between units. Our springs are reciprocal. What breaks reciprocity is the active force, a follower force that acts along each node's own heading and cannot be derived from an interaction potential, and the lateral offset gives the response of that heading to load a handedness. Because the offset acts only under load, a nonzero $d$ prescribes neither a fixed angular velocity nor a unique collective state, and achiral networks can still rotate through spontaneous symmetry breaking~\cite{baconnier_selective_2022,hernandez-lopez_model_2024}. The single node shows the same distinction in its simplest form: the lateral offset does not forbid the opposite orbit, but makes it harder to reach and, at sufficient drive, unstable (Supplementary Text).
 
Useful behavior that arises from mechanical design rather than control has a long history in robotics, exemplified by passive dynamic walkers~\cite{mcgeer_passive_1990}. M\"uller and Hoffmann distinguish morphology that facilitates control from morphological computation in a stricter sense, in which the body performs computation that a controller would otherwise have to perform~\cite{muller_what_2017}. The Casterbot belongs to the first category. Its inputs are the forces transmitted through the body and the boundaries it encounters, its response is caster reorientation and elastic deformation, and its output is the redistribution of propulsion directions and body motion. This response unfolds continuously as the Casterbot interacts with its surroundings, with dynamics set in advance by geometry. The motor commands are open loop, but its mechanics close a feedback loop. What distinguishes this form of morphological control is that its parameters are explicit and are changed by swapping a printed part.
 
Mechanical feedback has been exploited in several recent robotic collectives. Morphobots encode a force--orientation response in the geometry of their exoskeletons~\cite{ben_zion_morphological_2023}. Bucklebots use elastic buckling to organize propulsion and negotiate constrictions~\cite{xi_emergent_2024}, whereas the active solids of Veenstra et al.\ implement elastic interactions through local angle measurements and electronically prescribed torques~\cite{veenstra_adaptive_2025}. Granulobots combine reconfigurable magnetic connections with open-loop and local-feedback operating modes~\cite{saintyves_self-organizing_2024}, and multistable ciliary walkers switch locomotor states after environmental perturbations~\cite{mohanty_multimodal_2025}. In active solids built from self-propelled units, collective actuation has been tuned mechanically through the tension of the network~\cite{baconnier_discontinuous_2023}. Our implementation keeps the elastic connectivity fixed and passive and tunes the unit instead: two printed offsets set both the strength and the handedness of each node's response to load. Because the nodes roll on wheels and carry their own batteries, the Casterbot moves freely through its arena, which lets the same mechanics be studied in interaction with walls and gaps, as in the collision and escape experiments.
 
Moving through gaps narrower than the resting body is a recurring demand on soft-bodied organisms. In the Casterbot, escape requires coordinated deformation, and successful escapes follow a reproducible sequence in which the body stretches, rotates, and passes through one node at a time before relaxing to its resting shape. The load-dependent steering that sets shear-wave handedness can also act during contact with a boundary, which would link the gap-side preference of chiral rings to the geometry of their nodes. Geometry-dependent transport of chiral, self-aligning bristlebots offers a related example of motion conditioned by boundaries~\cite{wagner_geometry-induced_2026}.
 
The biological comparison concerns one ingredient of placozoan locomotion, a propulsion direction that responds to force. Our caster captures the self-alignment and the microscale chirality of placozoan cilia, but not their gait. Each cilium beats periodically and exerts a force that varies over the beat, whereas a round wheel applies a steady one; cams or noncircular wheels could reintroduce a phase-dependent force. Ciliary reorientation in \textit{Trichoplax} is also not purely mechanical: it depends on calcium signaling~\cite{leria_fast_2026}, and placozoan behavior involves peptidergic signaling~\cite{varoqueaux_high_2018}. The Casterbot therefore isolates the mechanical layer of coordination, which makes it possible to ask what that layer can do on its own.
 
In this study, we primarily focus on a single six-node ring configuration with homogeneous parameters, on one substrate and at one motor command. The grid of offsets was coarse, limited by the spacing of the detents, and each combination was sampled about ten times. Because the ring moved in a bounded arena and many transitions between behaviors were triggered by wall collisions, the measured state fractions reflect both the ring's intrinsic dynamics and its interactions with the walls. The Casterbot operates in an inertial regime, whereas placozoans live at low Reynolds number. Finally, runs with the mirrored caster reversed the direction of the shear wave but were less coherent than their unmirrored counterparts, which leaves open whether residual asymmetries in the hardware also bias the collective state.
 
Larger networks and other topologies, such as the triangular and kagome lattices that our bases already support, may express behaviors that a six-node ring cannot. Scaling the units down and operating them in a viscous fluid would bring the Casterbot closer to the overdamped regime in which placozoans live. Most intriguingly, varying the offsets, spring stiffness, and chirality across a large network could let a physical system store responses to its environment in its structure, moving from morphological control toward morphological computation. Because the nodes are untethered and carry their own power, such questions can eventually be pursued outside the laboratory, in environments it was not designed for. More broadly, our results suggest that cellular collectives without any centralized evolution of a controller can still embody emergent controllers from the get go. This enables multi-cellular clusters to select for specific behavior phenotype and guide the behavioral landscape to useful function such as escape. Our work presents a new platform to explore evolution of complex behavior in earliest cellular collectives with a physical modular and highly flexible platform. 

% =====================================================================
\section*{Materials and Methods}

\subsection*{Study design}
We characterized the caster node at three levels and then challenged the ring with a task: (i) a single unpowered node pushed along a linear rail, (ii) a single powered node in an elastic trap, (iii) a freely moving six-node ring in an open arena over a $4\times4$ grid of trail $l$ and lateral offset $d$, and (iv) the ring escaping through a gap narrower than its resting body. Every motor received the same fixed pulse-width-modulation (PWM) command (duty 250/255) in all experiments; the only variables were the printed offsets and, in the escape experiments, the side of the enclosure that held the gap. The unit of replication is one stroke on the rail, one release in the elastic trap (one recording for orbit radius and frequency), and one trial, recorded as one video, in the ring and escape experiments. Conditions were recorded in consecutive blocks of about ten trials or releases. Details of every analysis are given in the Supplementary Methods.

\subsection*{Robot hardware}
Each node's frame was 3D printed in polyethylene terephthalate glycol (PETG). A micro metal gear motor (500 rpm; Coliao) driving a 32-mm wheel is attached beneath the frame by a nylon bracket whose detents set the trail in 5-mm steps from 0 to 25~mm; a post with detents sets the lateral offset to 0, 6.43, 12.9 or 19.3~mm. We take $d>0$ for the standard caster, which displaces the wheel's contact point along $+\ep$, to the right of the heading as seen from above; the mirrored caster gives $d<0$. Each node carries a single-cell lithium battery and a circuit board with only a charger, a transistor that drives the motor and a 433-MHz receiver (Supplementary Methods). A node has a mass of 0.133~kg. Printed PETG springs join the nodes' hexagonal bases on a triangular lattice, with a rest spacing of $s_0=153$~mm and a single-spring stiffness of $k_s\approx54$~N\,m$^{-1}$. Measured on the linear rail, the motor's free speed is 0.44~m\,s$^{-1}$ and its stall force 1.87~N (table~\ref{tab:node_params}).

\subsection*{Tracking and coordinate conventions}
All experiments were filmed from overhead at 180 frames\,s$^{-1}$ (Daheng MER-160-227U3M, with a fisheye lens calibrated from checkerboard images). Each node carried a 45-mm AprilTag (tag36h11) fixed to its caster, whose position and in-plane angle give the node position $\xv_i$ and heading $\gamma_i$. Tags were detected with pupil-apriltags and their poses estimated with OpenCV; projecting each detection onto a table plane fitted to the whole video reduced the median frame-to-frame position jitter in the ring videos from 4.1 to 0.7~mm. The fixed offset between each tag's angle and its caster's rolling direction was removed wherever absolute headings were used (Supplementary Methods). Positions, angles and rates are given in image axes, with $x$ to the right and $y$ down, so a positive rotation is clockwise as seen from above. The model is written in the same axes, so $\ep=(-\sin\gamma,\cos\gamma)$ points to the right of the heading.

\subsection*{Single-node experiments}
\textit{Reorientation on a rail.} A single unpowered node, loaded by its own weight, was moved back and forth by hand along a horizontal linear rail, with one recording per trail. For each stroke between reversals (26 to 32 per trail), we computed the misalignment, the caster angle relative to the trailing orientation, against distance traveled since the reversal. The reorientation length is the distance over which $|\gamma|$ fell from $0.9\pi$ to $0.1\pi$.

\textit{Elastic trap.} A single powered node was held at the center of four printed springs and released repeatedly by hand from randomized positions and headings. Orbit radius and frequency were measured for each revolution about the mean node position, and each 60-s recording (three per trail) was summarized by its median revolution. Phase portraits show every release (42 at $d=0$, 38 at $d=19.3$~mm and 34 at $d=-19.3$~mm, all with $l=20$~mm), including its transient.

\subsection*{Ring experiments}
\textit{Protocol.} The six-node ring moved freely in a 1.22-m square arena with a medium-density fiberboard floor and walls. We recorded 10 or 11 independent 60-s trials for each combination of $l\in\{5,10,15,20\}$~mm and $d\in\{0,6.43,12.9,19.3\}$~mm (165 in total) and 11 trials with the mirrored caster ($l=10$~mm, $d=-19.3$~mm). The first 3~s after release were discarded.

\textit{Motion and elastic modes.} From the node velocities we computed the center-of-mass velocity $\mathbf{v}_{\rm cm}$ and the rigid rotation rate $\omega$ of the least-squares rigid motion. Deformations were measured in a body frame fitted in each frame to a regular hexagonal template of side $s_0$ and projected onto the template's nine deformation modes, which group by angular wavenumber $m$ (breathing, $m=0$; egg-shaped, $m=1$; shear, $m=2$; triangular, $m=3$). The softest $m=2$ pair, with amplitudes $Q_1$ and $Q_2$, is the shear pair (fig.~\ref{fig:sup_modes}).

\textit{Behavioral classification.} The kinetic energy of each frame was split into shares in translation ($p_{\rm T}$), rigid rotation ($p_{\rm R}$), the shear pair ($p_{\rm S}$) and all other deformations ($p_{\rm O}$), each averaged over a 1-s window. With threshold $c=0.5$, a frame is a shear wave if $p_{\rm S}+p_{\rm O}>c$ and $p_{\rm S}/(p_{\rm S}+p_{\rm O})>c$; otherwise a flock if $p_{\rm T}>c$; otherwise a rotor if $p_{\rm R}>c$; and otherwise heterogeneous. Varying $c$ by $\pm20\%$ changed the fraction of time in a behavior by a median of less than 0.01 (table~\ref{tab:classifier_sensitivity}).

\textit{Wall collisions.} We analyzed every collision of a flock with a wall, taken as the first contact (a node center within 30~mm of the boundary) after at least 1~s clear of the wall. For each collision we measured the rebound time, until the center of mass stopped moving into the wall; the lowest caster alignment $|\langle e^{i\gamma_k}\rangle_k|$ within 3~s of contact; and the re-flock time, until the ring was again an aligned flock moving away from the wall, censored at 5~s.

\textit{Shear waves and heading coherence.} For the shear pair we form $z=Q_1+iQ_2$ and define
\begin{equation}
\eta=\frac{|z|^2}{\sum_{j}Q_j^2},\qquad \Lambda=\frac{\mathrm{Im}(\bar z\dot z)}{|z||\dot z|}\in[-1,1],\qquad W=\eta\Lambda,
\label{eq:wave}
\end{equation}
where the sum runs over the deformation modes, so $\eta$ is the share of deformation in the pair, $\Lambda$ its circulation, and $|W|\to1$ for a pure traveling wave. A heading-wave order parameter $H$ is defined in the same way from the twists $q$ of the body-frame headings around the ring, of which $q^\ast$ is the nonzero twist with the largest share (Supplementary Methods). For Fig.~\ref{fig:strain_wave}E, each run was a rotor if $|\langle\omega\rangle|\ge1.5$~rad\,s$^{-1}$ and $\langle|\mathbf{v}_{\rm cm}|\rangle<0.15$~m\,s$^{-1}$; otherwise a shear wave if $|W|$, averaged over 1-s windows, exceeded 0.5 for at least half of the run and $|H|\ge0.3$; and otherwise not a shear wave. From the heading autocorrelation $C(\tau)=\langle e^{-i\gamma_k(t)}e^{i\gamma_k(t+\tau)}\rangle_{t,k}$, the coherent spin rate $\Omega$ is the initial slope of $\arg C(\tau)$ and the number of coherent turns, $|\Omega|\int_0^{10\,{\rm s}}|C(\tau)|\,d\tau/2\pi$, counts the turns a caster makes before its heading is forgotten.

\subsection*{Escape experiments}
The ring was placed in an enclosure with a single 200-mm gap at the left (L) or right (R) end of one wall. Each trial began with the ring flocking toward that wall and lasted until escape or 30~s after release. A trial escaped when every node center had crossed the gate, the line across the gap; failed trials were scored as rotor if the ring made at least three net rotations while trapped, a rule fixed before inspecting the outcomes, and as stuck otherwise. With $d=0$ and the gap on side L, we recorded 10 or 11 trials at each of $l=5$, 10, 15, 20 and 25~mm. At $l=20$~mm we recorded 10 trials in each of four chiral conditions, $d=+19.3$ or $-19.3$~mm with the gap on side L or R. Mirroring both the Casterbot ($d\to-d$) and the enclosure (L$\leftrightarrow$R) maps each condition onto another, so we pooled the pair in which the trapped ring's rotation turned it toward the gap, $(+d,\mathrm{R})$ and $(-d,\mathrm{L})$, and the pair in which it turned it away, $(+d,\mathrm{L})$ and $(-d,\mathrm{R})$. Passage time runs from the first node crossing the gate to the last, and the aspect ratio is $\sqrt{g_{\max}/g_{\min}}$, from the eigenvalues of the gyration tensor of the node positions.

\subsection*{Model analysis}
The stability of Eqs.~\ref{eq:pos}--\ref{eq:head} for a single node in a linear, isotropic trap was analyzed symbolically in the caster's frame (fixed points, Jacobians and Routh--Hurwitz conditions) and checked by numerical integration; basins of attraction were estimated from 200 random releases in each of 24 random parameter sets (Supplementary Text). No parameter of this analysis was fitted to the Casterbot.

\subsection*{Statistical analysis}
Frames and collisions within a trial are not independent, so quantities that vary within a trial were summarized per trial before testing (for example, each trial's median re-flock time). Trends with trail were tested with Spearman rank correlations across trials. Because each condition was sampled about ten times, outcomes are reported as the observed number and fraction of trials ($k/n$) without probability estimates, and fractions were compared with Fisher's exact test. Values are given as the median and interquartile range or as the mean $\pm$ standard deviation over trials or releases, as stated in each figure legend. Tests are two-sided, with no correction for multiple comparisons. Because conditions were recorded in blocks, trail and offset are confounded with recording order and battery state. Analysis used Python 3.13 with NumPy 2.2, SciPy 1.15, pandas 2.2, OpenCV 4.10, pupil-apriltags 1.0, Matplotlib 3.10 and SymPy 1.14. Analysis code was written and revised with the help of Claude Code (Anthropic; Claude Opus 4.8 and Opus 5.5), an AI coding assistant. All code was reviewed by the authors, and every value reported in the paper was regenerated by running the released scripts on the raw videos. The experimental design, data collection and interpretation are the authors' own.

% =====================================================================
% REVIEW-CLEANUP: nonprinting template example/instruction block follows.
% TEMPLATE ONLY: \noindent\ Do not indent text immediately after an equation.
% TEMPLATE ONLY: They can be referred back to as e.g.~Equation~\ref{eq:example}.

% TEMPLATE ONLY: Formatting:
% TEMPLATE ONLY: Use a non-breaking space between a number and its unit e.g.~7.4~km,
% TEMPLATE ONLY: and thin spaces between different parts of a unit e.g.~12~m\,s$^{-1}$.
% TEMPLATE ONLY: Use $\pm$ (not parentheses) to indicate uncertainties e.g.~$g=9.8\pm0.2$~m\,s$^{-2}$.

% Research Articles and Reviews split the text into sections using headings
% Use a short (up 6 words) descriptive phrase, not generic 'Results' or 'Conclusions'
% Most other formats do not have headings, see the journal instructions to authors for details

% If your text is very short you might need to uncomment the following line to avoid
% layout problems with the figures and tables.
%\newpage

%%%%%%%%%%%%%%%% MAIN TEXT FIGURES %%%%%%%%%%%%%%%
\begin{figure} % Do NOT use \begin{figure*}
	\centering
	\includegraphics[width=1\textwidth]{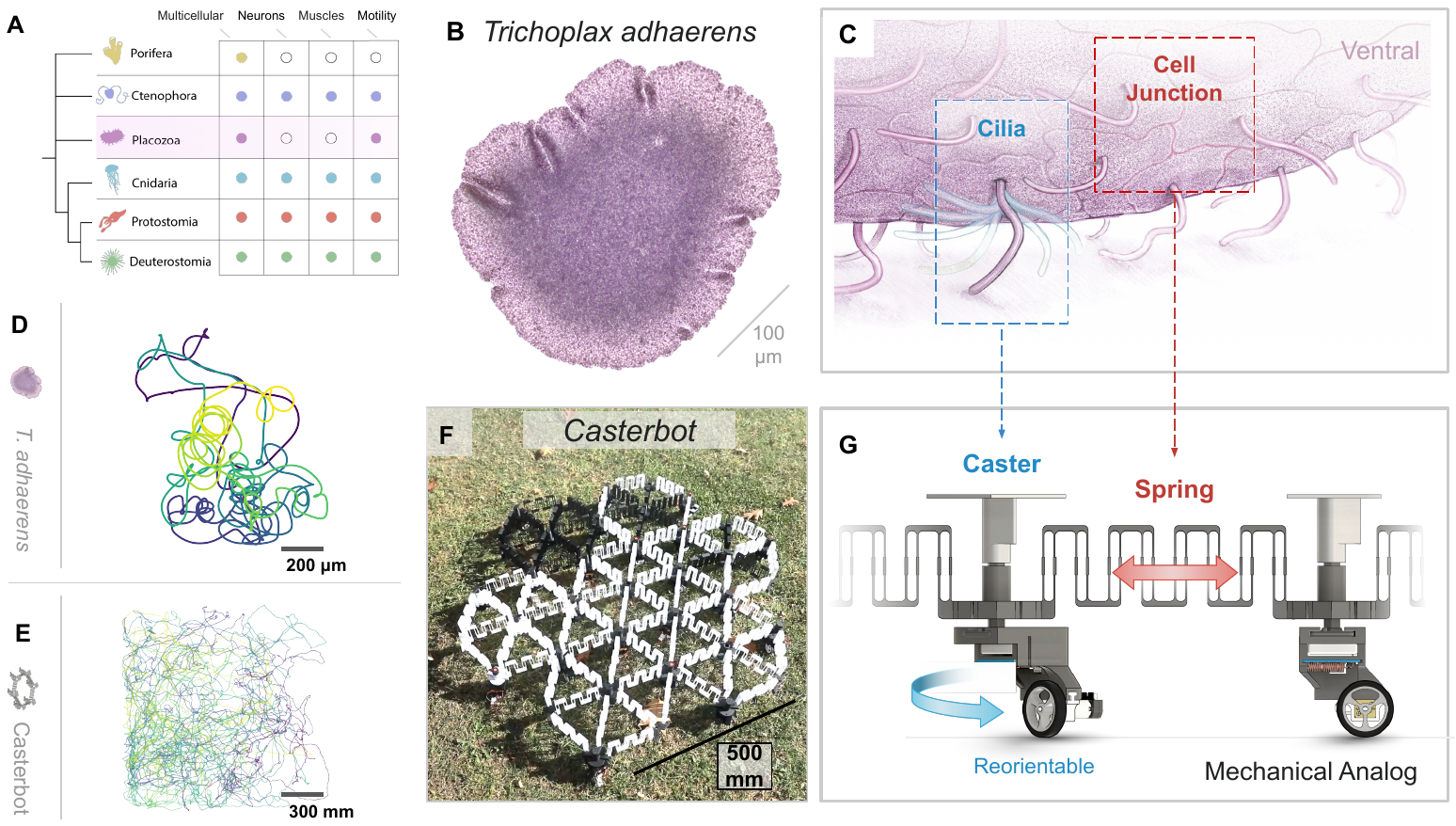} % 
	\caption{\textbf{The aneuronal placozoan \textit{Trichoplax adhaerens} is analogous to a spring-connected network of motorized caster wheels.}
    (\textbf{A}) Multicellularity, neurons, muscles and motility across animal lineages (filled circles, present; open circles, absent). Placozoa (highlighted) are multicellular and motile but have neither neurons nor muscles. Phylogeny from ~\cite{laumer_revisiting_2019},~\cite{schultz_ancient_2023}, traits from ~\cite{moroz_ctenophore_2014},~\cite{smith_novel_2014}. (\textbf{B}) Brightfield image of \textit{T.~adhaerens}, a flat animal with no fixed front or back. Scale bar, 100~$\mu$m. (\textbf{C}) Illustration of the ventral surface. The animal walks on its ventral cilia, which press against the substrate like legs; forces transmitted between cells through the cell junctions of the elastic tissue reorient the cilia and, with them, the direction in which each pushes. (\textbf{D}) Trajectory of a single \textit{T.~adhaerens} confined in a 1-mm-diameter enclosure. Scale bar, 200~$\mu$m. (\textbf{E}) Five-minute track of a freely moving Casterbot ring in the arena, colored by time. Scale bar, 300~mm. (\textbf{F}) A 37-node Casterbot. Scale bar, 500~mm. (\textbf{G}) The mechanical analogy. Each node's caster reorients freely in response to forces on its base, as a cilium does, and the printed springs between nodes couple neighboring nodes, as cell junctions couple cells. No node senses, computes or steers: every motor receives the same fixed command.
    }
	\label{fig:overview} % give each figure a logical label name
\end{figure}

\begin{figure} % Do NOT use \begin{figure*}
	\centering
	\includegraphics[width=.99\textwidth]{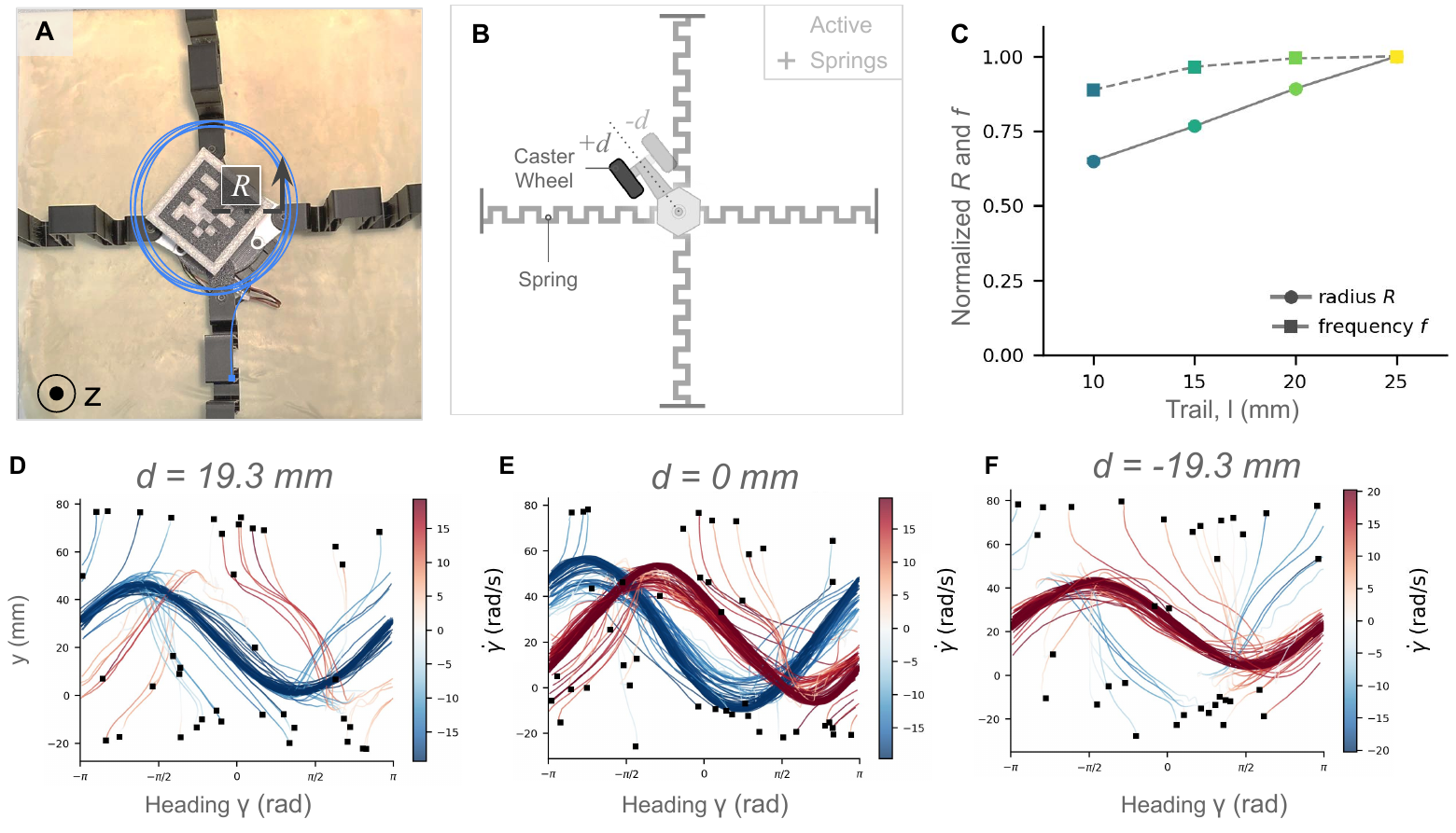} 
    \caption{\textbf{A single node in an elastic trap orbits with a handedness selected by the lateral offset.}
    (\textbf{A}) The elastic trap seen from above: a powered node held by its base at the center of four printed springs, which pull it back toward the center when it is displaced. The node was released repeatedly by hand from randomized positions and headings, with its motor at a fixed command. Blue, a qualitative example of an orbit of radius $R$. (\textbf{B}) Schematic of the trap, showing the caster wheel, the springs, and the wheel positions for a positive and a negative lateral offset ($+d$, $-d$). (\textbf{C}) Orbit radius $R$ and frequency $f$ versus trail $l$ at $d=0$, each normalized by its value at $l=25$~mm ($R=33.5$~mm, $f=3.11$~Hz). Points, mean over three 60-s recordings per trail, each summarized by its median revolution; the standard deviations across recordings (at most 0.008 of the normalized value) are smaller than the symbols. (\textbf{D} to \textbf{F}) Phase portraits of heading $\gamma$ versus position $y$ for every release at $l=20$~mm, colored by heading rate $\dot\gamma$ (red, clockwise; blue, counterclockwise, as seen from above): (D) standard caster, $d=19.3$~mm, 38 releases; (E) $d=0$, 42 releases; (F) mirrored caster, $d=-19.3$~mm, 34 releases. Black squares mark the start of each release, and release transients are included. Releases converge onto a sustained orbit, in which the heading turns once per revolution at a fixed angle to the spring force; it appears as a dense sinusoidal band. At $d=0$ orbits of both senses occur (red and blue bands); with a lateral offset almost all releases settle into a single sense, set by the sign of $d$.}
	\label{fig:1n2d} % give each figure a logical label name
\end{figure}

\begin{figure} % Do NOT use \begin{figure*}
	\centering
	\includegraphics[width=1\textwidth]{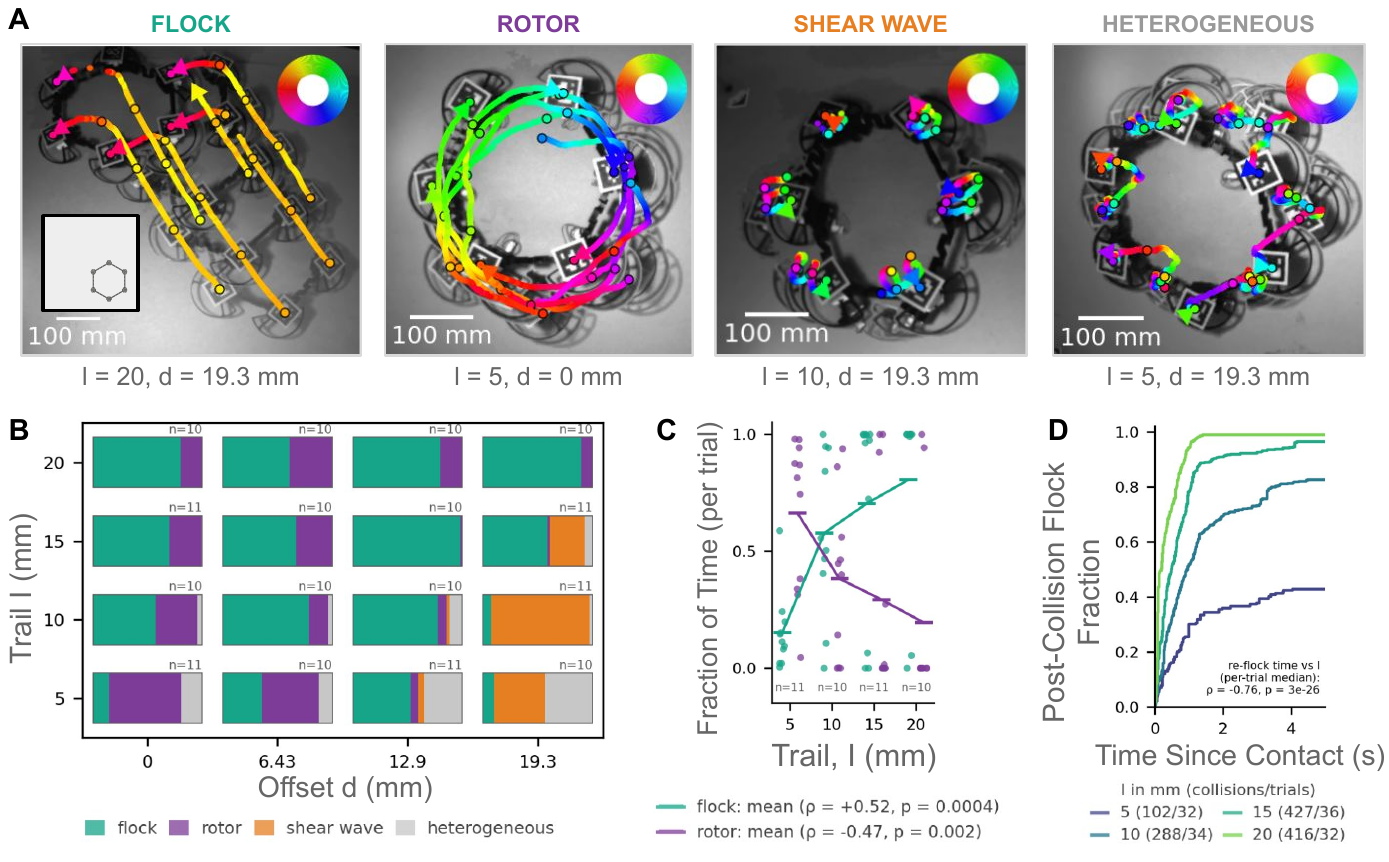}
    \caption{\textbf{The two offsets set the mix of behaviors of a freely moving six-node ring.}
    Frames were classified by how the kinetic energy divides among translation, rigid rotation, the shear pair of deformation modes and all other deformations (figs.~\ref{fig:sup_modes} and \ref{fig:sup_energy}): a flock translates with its casters aligned, a rotor spins in place as a rigid body, a shear wave carries a deformation around the ring (Fig.~\ref{fig:strain_wave}), and other frames are heterogeneous. (\textbf{A}) An example of each behavior, with its trail $l$ and lateral offset $d$. Five frames are overlaid, earlier ones fainter; tracks are colored by caster heading (color wheel), and arrowheads show the direction of motion; inset (flock), the ring's position in the arena. Scale bars, 100~mm. (\textbf{B}) Fraction of time in each behavior for each combination of $l$ and $d$, pooled over all frames of all trials (excluding the first 3~s after release); $n$, number of 60-s trials. Shear waves occur only with $d\neq0$. (\textbf{C}) Fraction of time flocking and rotating versus trail at $d=0$. Points, trials; bars and lines, means over trials; $\rho$, Spearman correlation across trials. (\textbf{D}) Recovery from wall collisions made by a flocking ring: fraction of collisions after which the ring had re-formed a flock moving away from the wall, versus time since contact, for each trail pooled over $d$ and averaged over trials; legend, collisions/trials. Inset text, Spearman correlation of each trial's median re-flock time with trail.
    }
	\label{fig:behavioral_states} % give each figure a logical label name
\end{figure}

\begin{figure} % Do NOT use \begin{figure*}
	\centering
	\includegraphics[width=1\textwidth]{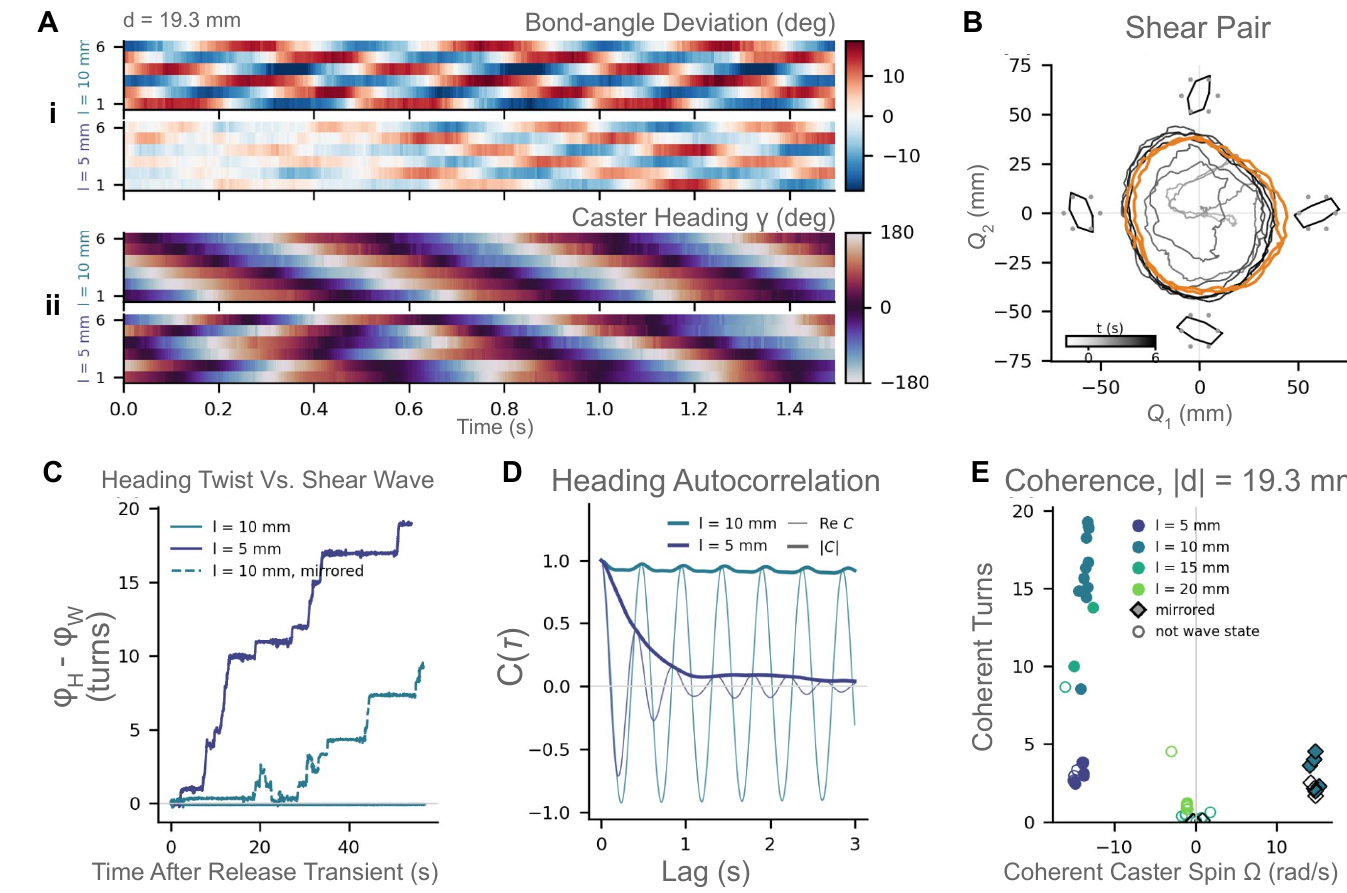} % for an image 
    \caption{\textbf{A lateral offset drives shear waves whose direction follows its sign.}
    In a shear wave, deformation concentrates in the shear pair, the ring's two softest modes (fig.~\ref{fig:sup_modes}), and travels around the ring with the caster headings. (\textbf{A}) Kymographs over 1.5~s at $d=19.3$~mm, nodes 1 to 6 in ring order: (i) bond-angle deviation, the interior angle minus $120^\circ$; (ii) heading $\gamma$. Upper rows, $l=10$~mm; lower rows, $l=5$~mm. Diagonal stripes, patterns traveling around the ring. (\textbf{B}) Shear-mode amplitudes $Q_1$ and $Q_2$ ($l=10$~mm) from release (gray) onto the circulating state (orange), a loop of nearly constant radius: the deformation rotates rather than oscillating in place. Insets, ring shapes (deformation $3\times$); dots, regular hexagon. (\textbf{C}) Phase difference between the heading twist ($\varphi_H$; neighboring headings differ by $60^\circ$) and the shear wave ($\varphi_W=\arg(Q_1+iQ_2)$) after release. Flat, locked; steps, slips of one turn. Runs as in (A), plus $l=10$~mm with the mirrored caster. (\textbf{D}) Heading autocorrelation $C(\tau)$ at lag $\tau$ for the runs in (A); thin lines, real part; thick lines, $|C|$. (\textbf{E}) Coherent turns (turns a caster makes before its heading decorrelates) versus coherent spin rate $\Omega$ (negative, counterclockwise from above) for all runs at $|d|=19.3$~mm (10, 11, 11 and 10 at $l=5$, 10, 15 and 20~mm), colored by trail. Diamonds, mirrored caster ($d=-19.3$~mm, 11 runs); open symbols, runs not classified as shear waves.}
	\label{fig:strain_wave} % give each figure a logical label name
\end{figure}

\begin{figure} % Do NOT use \begin{figure*}
	\centering
	\includegraphics[width=1\textwidth]{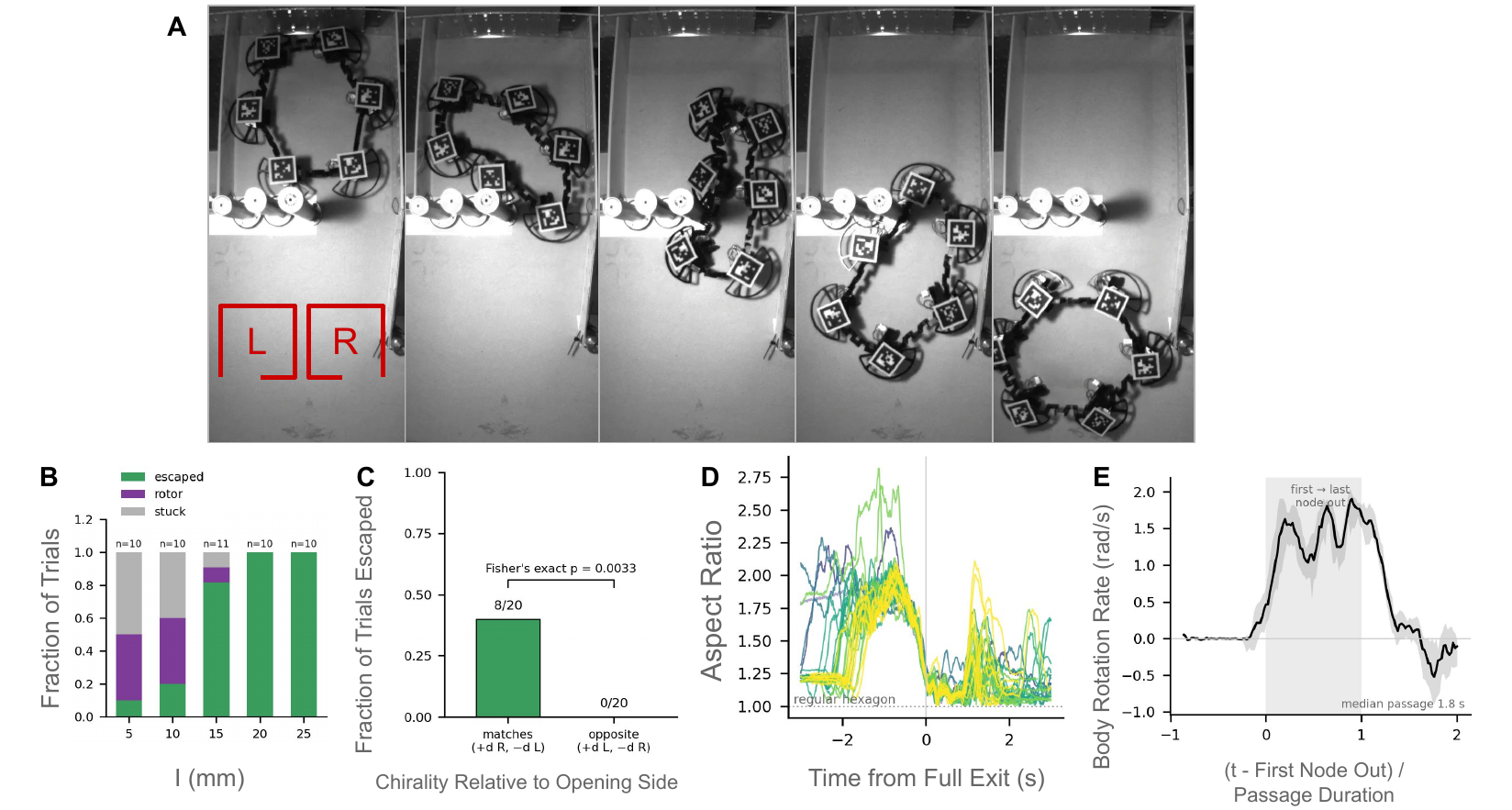} 
    \caption{\textbf{The trail sets how often the ring escapes through a narrow gap.}
    Each trial started with the ring flocking toward a wall with a 200-mm gap, narrower than the undeformed ring (265~mm), and lasted at most 30~s; an escape required every node to cross the gate, the line across the gap. (\textbf{A}) Frames from an escape at $l=20$~mm and $d=0$, left to right: the ring passes through the gap one node at a time, rolling and stretching, then recovers its shape. Red boxes, the two gap positions, left (L) and right (R). (\textbf{B}) Outcome of each trial versus trail $l$ at $d=0$: escaped; rotor, at least three net rotations while trapped; or stuck. $n$, number of trials. (\textbf{C}) Escape at $l=20$~mm and $|d|=19.3$~mm, with mirror-image conditions pooled. In the matching pair ($+d$ with the gap on R, $-d$ on L), the rotation sense set by $d$ rolls the trapped ring toward the gap; in the opposite pair ($+d$ on L, $-d$ on R), away from it. Labels, escapes/trials; Fisher's exact test. (\textbf{D}) Aspect ratio $\sqrt{g_{\max}/g_{\min}}$, from the eigenvalues of the gyration tensor of the node positions, versus time from full exit (the last node across the gate) for each of the 32 escapes at $d=0$, colored by trail from dark blue ($l=5$~mm) to yellow ($l=25$~mm); dotted line, regular hexagon. (\textbf{E}) Rigid-body rotation rate, signed positive during passage, versus time since the first node crossed the gate divided by the passage duration (gray band, first to last node out). Line, median over the same 32 escapes; shading, interquartile range. Median passage time, 1.8~s.
    }
	\label{fig:escape} % give each figure a logical label name
\end{figure}
%%%%%%%%%%%%%%%% MAIN TEXT TABLES %%%%%%%%%%%%%%%

% REVIEW-CLEANUP: nonprinting template example/instruction block follows.
% TEMPLATE ONLY: \begin{table} % Do NOT use \begin{table*}
% TEMPLATE ONLY: 	\centering
	% Captions go above tables
% TEMPLATE ONLY: 	\caption{\textbf{All captions must start with a short bold sentence, acting as a title.}
% TEMPLATE ONLY: 		Then explain what is being listed in the table, the meaning of each column etc.
% TEMPLATE ONLY: 		Captions are placed above tables.}
% TEMPLATE ONLY: 	\label{tab:example} % give each table a logical label name
% TEMPLATE ONLY: 	
% TEMPLATE ONLY: 	\begin{tabular}{lccc} % four columns, alignment for each
% TEMPLATE ONLY: 		\\
% TEMPLATE ONLY: 		\hline
% TEMPLATE ONLY: 		Sample & $A$ & $B$ & $C$\\
% TEMPLATE ONLY: 		 & (unit) & (unit) & (unit)\\
% TEMPLATE ONLY: 		\hline
% TEMPLATE ONLY: 		First & 1 & 2 & 3\\
% TEMPLATE ONLY: 		Second & 4 & 6 & 8\\
% TEMPLATE ONLY: 		Third & 5 & 7 & 9\\
% TEMPLATE ONLY: 		\hline
% TEMPLATE ONLY: 	\end{tabular}
% TEMPLATE ONLY: \end{table}

%%%%%%%%%%%%%%%% REFERENCES %%%%%%%%%%%%%%%

\clearpage % Clear all remaining figures and tables then start a new page

% The list of references goes after the main text and before the acknowledgements
% When preparing an initial submission, we recommend you use BibTeX, like this:
%
\bibliography{Casterbot_bibtex} % for a file named science_template.bib
\bibliographystyle{sciencemag}

\section*{Acknowledgments}
\noindent We thank I.~Ho, M.~Bull, B.~Foster, and V.~Patil for discussions, R.~Konte for illustrations, and C.~Brannon for the image of \textit{T.~adhaerens}. We also thank everyone in Prakash Lab for broader discussions around this work. 
\textbf{Funding:} ARIA, Moore Foundation
\textbf{Author contributions:} A.L. and M.P designed the research. A.L designed the Casterbot design in discussion with M.P. A.L performed experiments. A.L and M.P developed analytical tools. A.L. developed simulations and analyzed the data in discussion with M.P. A.L and M.P wrote and edited the manuscript. 
\textbf{Competing interests:} The authors declare no competing interests.
\textbf{Data and materials availability:} Available upon request. 
\textbf{Artificial Intelligence Disclosure:} Claude Code (Anthropic; models Claude Opus 4.8 and Claude Opus 5.5) was used to write and revise analysis and plotting code, to edit manuscript text, and to prepare the data and code repository. The authors directed all of this work, reviewed and verified every output, and take full responsibility for the content of the paper.

%%%%%%%%%%%%%%%% SUPPLEMENT LIST %%%%%%%%%%%%%%%

% List the contents of your Supplementary Materials, including the numbers of any
% supplementary figures, tables, external data files etc. and any references that are
% cited only in the supplement. No references are currently cited only in the supplement;
% if any are added, insert: References \textit{(N-\arabic{enumiv})}\\
\section*{Supplementary materials}
Supplementary Methods\\
Supplementary Text\\
Figs. S1 to S3\\
Tables S1 and S2\\
Movies S1 to S5

%%%%%%%%%%%%%%%% END OF MAIN TEXT %%%%%%%%%%%%%%%

\newpage

%%%%%%%%%%%%%%%% START OF SUPPLEMENT %%%%%%%%%%%%%%%

% Figures, tables, equations and pages in the supplement are numbered S1, S2 etc.
\renewcommand{\thefigure}{S\arabic{figure}}
\renewcommand{\thetable}{S\arabic{table}}
\renewcommand{\theequation}{S\arabic{equation}}
\renewcommand{\thepage}{S\arabic{page}}
\setcounter{figure}{0}
\setcounter{table}{0}
\setcounter{equation}{0}
\setcounter{page}{1} % not 0 as \newpage already started a supplementary page
% References continue the numbering from the main text.

%%%%%%%%%%%%%%%% SUPPLEMENT TITLE PAGE %%%%%%%%%%%%%%%

\begin{center}
\section*{Supplementary Materials for\\ \scititle}

% Author list for the supplement
% Indicate the corresponding authors, but do NOT include institutions here
Alexander~Leffell,
Manu~Prakash$^{\ast}$\\ % we're not in a \author{} environment this time, so use \\ for a new line
\small$^\ast$Corresponding author. Email: manup@stanford.edu
\end{center}

\subsubsection*{This PDF file includes:}
Supplementary Methods\\
Supplementary Text\\
Figs. S1 to S3\\
Tables S1 and S2\\
Captions for Movies S1 to S5

\subsubsection*{Other Supplementary Materials for this manuscript:}
Movies S1 to S5

\newpage

%%%%%%%%%%%%%%%% SUPPLEMENTARY METHODS %%%%%%%%%%%%%%%

\section*{Supplementary Methods}

\subsection*{Hardware components}
Frames were printed on a Bambu Lab X1C printer, and the trail bracket was made of nylon by selective laser sintering. Each node holds a single-cell rechargeable lithium battery (EEMB 653042, 820~mAh) and a control printed circuit board that carries only a lithium charging integrated circuit (MCP73831), a metal--oxide--semiconductor field-effect transistor that drives the motor, a 433-MHz on--off keying receiver (WF480RA) with its antenna, and connectors. The frame turns on an integrated shaft supported by a thrust bearing (F10-17M, Uxcell). The springs are glued to the hexagonal bases with plastic cement; the bases allow arbitrary configurations on a triangular lattice. An earlier, fully sensorized design used a wheel encoder, a magnetic heading encoder and a six-channel slip ring; because the slip ring required delicate wiring and did not scale, we replaced on-board sensing with overhead tracking.

\subsection*{Tag detection and table-plane projection}
Tags were detected in every full-resolution frame with the pupil-apriltags library, accepting up to two corrected bit errors, with sub-pixel corner refinement except for corners within 6 pixels of the image border. Each pose was found with the infinitesimal plane-based pose estimation (IPPE) solver in OpenCV, using the calibrated fisheye model. For each video, one plane was fitted by singular value decomposition to the camera-frame positions of all node detections. Points farther than three median absolute deviations from the plane were rejected and the fit was repeated, with two rounds of rejection. Each detection was then placed where the camera ray through the tag center meets this plane, which keeps the metric scale of the tag poses while removing the error in the depth of a single small tag, which otherwise leaks into its in-plane position. Over the 176 ring videos, the median frame-to-frame jitter of position (second difference) fell from 4.1~mm to 0.7~mm (range 0.3 to 1.5~mm). Gaps in a track were filled by linear interpolation, using the unwrapped heading for $\gamma$. The cyclic order of the ring, which defines the spring connections, was determined from the data: in each frame the nodes were ordered by polar angle about their centroid, and the most frequent order (compared as an undirected set of neighbor pairs) defined the spring connections and the rotational sense of the ring.

\subsection*{Heading offsets of the tags}
The tag rotates with the caster, and its in-plane angle sits at a fixed offset of about $180^\circ$ from the rolling direction. For the single-node experiments, this offset was measured from straight rolling (frames with speed above 0.15~m\,s$^{-1}$ and turning rate below 0.5~rad\,s$^{-1}$) as the circular mean angle between the velocity and the tag, and removed. For the ring, the offset between each node's tag angle and its rolling direction was estimated separately for every parameter set, as the circular mean of $\gamma_{{\rm tag},k}-\arg\mathbf{v}_{\rm cm}$ over that set's flocking frames, and subtracted where headings of different nodes were compared directly (caster alignment after a wall collision and the track colors in Fig.~\ref{fig:behavioral_states}A). In the four sets with $d=0$, which were recorded on a different day from the other sets, the tags of two nodes had been mounted rotated by about $180^\circ$ relative to the other four, and the correction removes this difference. Spin rates, heading autocorrelations and shares of heading twists do not change under an offset common to all nodes and were computed from the tag angles directly.

\subsection*{Single-node recordings}
On the rail, the node was mounted to the horizontal rail through a vertical linear rail, so that the wheel's normal load came from the node's own weight, and its base was moved by hand. The direction of travel was taken as the principal axis of the node's positions, and the velocity along it was computed with a Savitzky--Golay derivative (0.35-s window, third order); strokes were delimited by reversals of this velocity. The first stroke of each recording, which starts from a perpendicular pose, was excluded. The reorientation length is reported as the median and interquartile range over strokes and was fitted linearly against trail for $l=5$--25~mm. In the elastic trap, each recording was split into independent releases wherever the tag was hidden for at least 0.5~s, which corresponds to the node being covered by hand and repositioned, and segments shorter than 0.25~s were discarded. For orbit radius and frequency, each 60-s recording was trimmed by its first 2~s, the orbit center was taken as the mean node position, and the polar angle about it was unwrapped and cut at each completed turn. Each revolution gave a frequency (the inverse of its period) and a radius (the root-mean-square distance from the center). In the phase portraits, the heading rate is a Savitzky--Golay derivative of the unwrapped heading (0.35-s window, third order), and segments crossing the $\pm\pi$ branch cut are omitted.

\subsection*{Rigid-body motion and elastic modes of the ring}
Node velocities $\mathbf{v}_k$ were obtained with a Savitzky--Golay derivative (cubic, 7 frames, 39~ms). The center-of-mass velocity is $\mathbf{v}_{\rm cm}=N^{-1}\sum_k\mathbf{v}_k$ and the rigid rotation rate is $\omega=\sum_k\mathbf{r}_k\times\mathbf{v}'_k/\sum_k|\mathbf{r}_k|^2$, with $\mathbf{r}_k=\xv_k-\xv_{\rm cm}$ and $\mathbf{v}'_k=\mathbf{v}_k-\mathbf{v}_{\rm cm}$. The caster spin rate is the least-squares slope of each unwrapped heading, averaged over nodes. In each frame, the rotation $\Theta(t)$ that best aligns the hexagonal template with the node positions was found in closed form by the two-dimensional Kabsch method, giving body-frame displacements $\mathbf{q}_k=R(-\Theta)(\xv_k-\xv_{\rm cm})-\xv^0_k$, which were projected onto the normal modes of the template. Modal amplitudes $Q_j(t)$ were taken relative to each trial's mean shape.

\begin{figure} % Do not use \begin{figure*}
	\centering
	\includegraphics[width=0.6\textwidth]{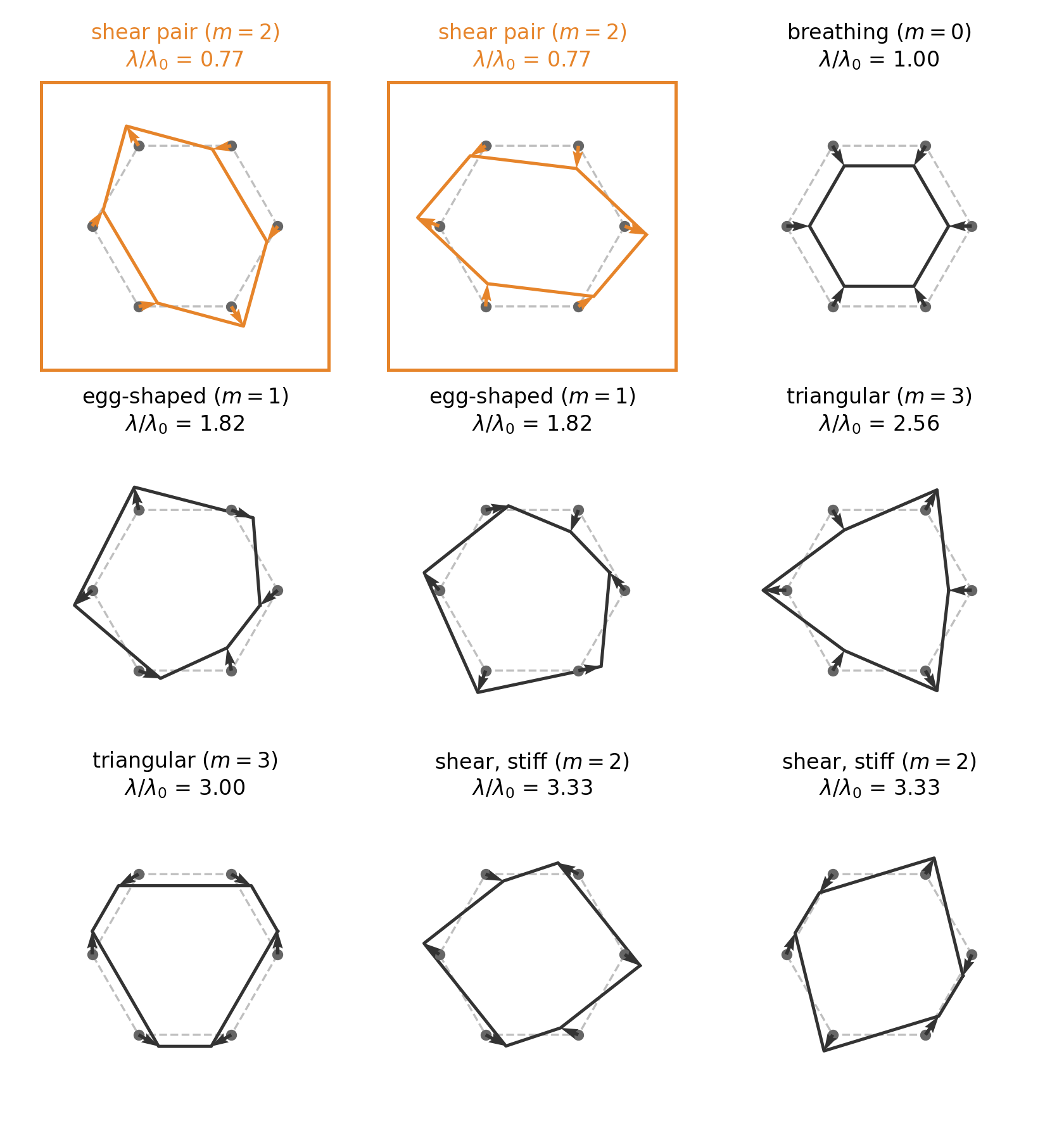}
	\caption{\textbf{Deformation modes of the hexagonal ring.}
		The nine deformation modes of the regular hexagonal template with relaxed springs and weak bending stiffness ($\kappa/k=0.005$), grouped into sectors of angular wavenumber $m$: breathing ($m=0$), egg-shaped ($m=1$), shear ($m=2$) and triangular ($m=3$). Arrows show the node displacements of each mode on the rest hexagon (dashed), and solid lines the deformed ring; modes are ordered from softest to stiffest, and $\lambda/\lambda_0$ is each eigenvalue relative to that of the breathing mode. The softest $m=2$ pair (orange), the shear pair used throughout, is the softest deformation of the ring; the second $m=2$ pair is about four times stiffer.}
	\label{fig:sup_modes}
\end{figure}

The template is a regular hexagon of side $s_0$ whose six edges are springs at their rest length, with a bending stiffness at each node about the $120^\circ$ interior angle ($\kappa/k=0.005$), which removes the three floppy mechanism modes of a six-spring ring. Of its 12 normal modes, the three rigid-body modes were excluded, leaving nine deformation modes. Rotating the ring by one node commutes with the stiffness matrix. Within each set of degenerate modes, we therefore re-expressed the modes with the real Schur form of that rotation, which gives uniquely defined sectors: pairs of modes on which the rotation acts by an angle $2\pi m/N$, with angular wavenumber $m$, or single modes with $m=0$ or $m=N/2$. The softest two-dimensional sector with $m=2$ is the shear pair used throughout (fig.~\ref{fig:sup_modes}).

\subsection*{Behavioral classification}
\begin{figure} % Do not use \begin{figure*}
	\centering
	\includegraphics[width=0.6\textwidth]{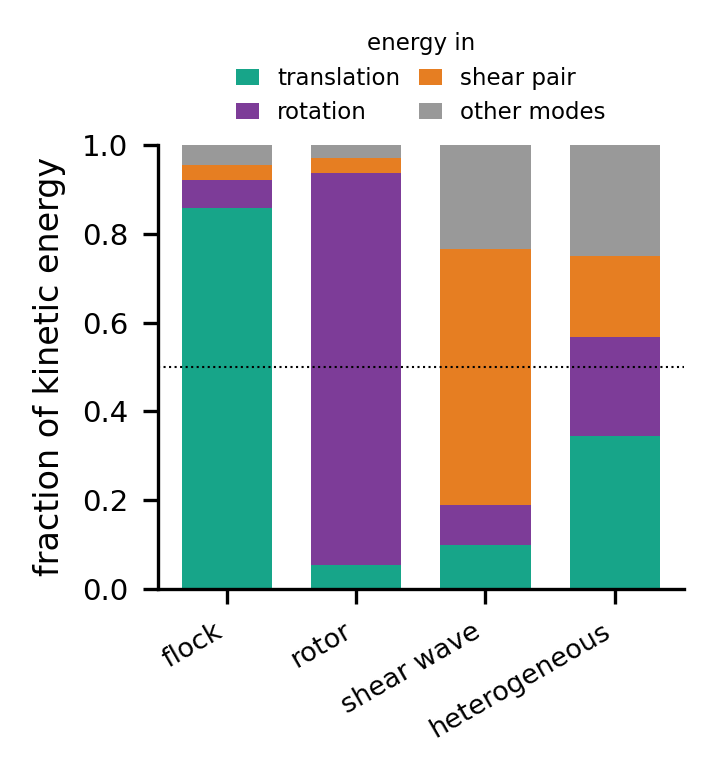}
	\caption{\textbf{Kinetic energy of each behavior.}
		Mean shares of the kinetic energy in translation ($p_{\rm T}$), rigid rotation ($p_{\rm R}$), the shear pair ($p_{\rm S}$) and all other deformations ($p_{\rm O}$) over the wall-free frames assigned to each behavior, pooled across trials and combinations of $l$ and $d$ (1-s smoothing). Dotted line, the classification threshold $c=0.5$. Wall-free time (trials) per behavior: flock 15.3~min (145), rotor 20.9~min (74), shear wave 14.6~min (45), heterogeneous 6.2~min (75), from 165 trials.}
	\label{fig:sup_energy}
\end{figure}

With unit node mass, the kinetic energy $K=\frac{1}{2}\sum_k|\mathbf{v}_k|^2$ of each frame was split into four non-negative parts: translation $K_{\rm T}=\frac{1}{2}N|\mathbf{v}_{\rm cm}|^2$; rigid rotation $K_{\rm R}=\frac{1}{2}\omega^2\sum_k|\mathbf{r}_k|^2$, the kinetic energy of the least-squares rigid motion minus $K_{\rm T}$; the shear pair $K_{\rm S}$, the kinetic energy of its two modal velocities; and all other deformations $K_{\rm O}=K-K_{\rm T}-K_{\rm R}-K_{\rm S}$. Each part was averaged over a 1-s moving window and divided by the total, giving the shares $p_{\rm T}$, $p_{\rm R}$, $p_{\rm S}$ and $p_{\rm O}$. The two-level rule for the shear wave is needed because a traveling shear wave shares its energy with slow translation and with stiffer modes (fig.~\ref{fig:sup_energy}). The mean kinetic-energy shares of the frames assigned to each behavior, pooled over the wall-free frames of all trials and combinations (1-s smoothing), are shown in fig.~\ref{fig:sup_energy}. Because the behaviors are defined from these shares, the figure shows how strongly each behavior is concentrated in one part of the energy rather than testing the classification. In Fig.~\ref{fig:behavioral_states}B, the fraction of time in each behavior pools all frames of all trials of a combination; in Fig.~\ref{fig:behavioral_states}C, it is computed per trial, and lines connect the means over trials, which nearly equal the pooled fractions because the recordings have nearly equal length (57 to 60~s, of which the first 3~s were discarded).

To test the sensitivity of the classification, the threshold $c$ was set to 0.4 and 0.6, $\pm20\%$ of its value, and the fraction of time in each behavior was recomputed for every combination of $l$ and $d$ (165 trials; table~\ref{tab:classifier_sensitivity}). Rotor fractions were the least sensitive, and the largest changes were in heterogeneous time. The behavior holding the largest fraction of time changed in 2 of the 16 combinations, both at $l=5$~mm and at $c=0.6$: from flock to heterogeneous at $d=12.9$~mm and from shear wave to heterogeneous at $d=19.3$~mm.

\subsection*{Episodes and persistence of behaviors}
\begin{figure} % Do not use \begin{figure*}
	\centering
	\includegraphics[width=0.6\textwidth]{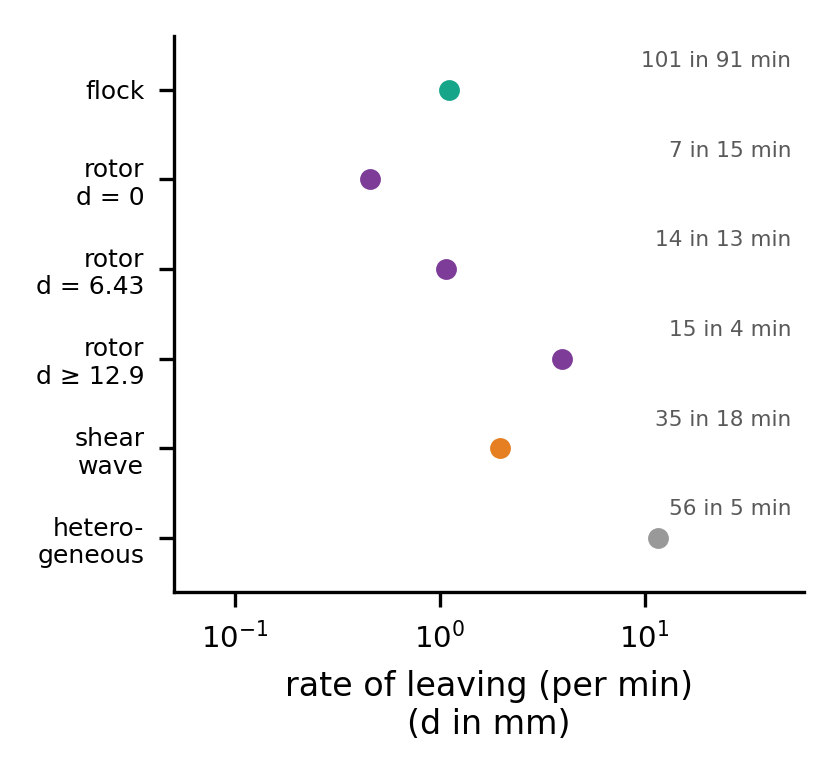}
	\caption{\textbf{Persistence of each behavior.}
		Rate of leaving each behavior: the number of exits from its episodes (at least 1.5~s long) divided by the total time spent in them, pooled over all trials. Rotors are shown separately for $d=0$, $d=6.43$~mm and $d\ge12.9$~mm. Labels give the number of exits and the total time spent in that behavior.}
	\label{fig:sup_persistence}
\end{figure}

Frames were classified with 0.5-s smoothing and segmented into runs of constant behavior. Runs lasting at least $t_{\rm min}=1.5$~s are episodes; shorter runs were treated as transitions, and consecutive episodes of the same behavior separated only by transitions were merged. An episode ends when it is followed by an episode of a different behavior; the last episode of a trial ends with the recording. The number of exits from rotor episodes at $d=0$ was 10, 7 and 6 (in about 15~min of rotation) for $t_{\rm min}=1$, 1.5 and 2.5~s. The rate of leaving a behavior (fig.~\ref{fig:sup_persistence}) is the number of exits from its episodes divided by the total time spent in them, pooled over all trials. For rotors it was computed separately for $d=0$, $d=6.43$~mm and $d\ge12.9$~mm.

\subsection*{Wall collisions}
The arena boundary was taken as the 0.2th to 99.8th percentile range of all recorded node positions ($1.05\times1.06$~m for the node centers), and a node touched the wall when its center came within 30~mm of it. Frames were classified with 0.5-s smoothing. A contact was analyzed as a collision when it was the first contact after at least 1~s clear of the wall, at least 80\% of the frames from 1.0 to 0.2~s before contact were flocking frames, the incoming center-of-mass speed was at least 0.1~m\,s$^{-1}$, and the incoming velocity was within $60^\circ$ of the normal of the wall touched (the wall nearest to any node at contact). Caster headings were corrected for the tag offsets as above. The ring had re-flocked when its alignment was at least 90\% of its incoming value and its frames were flocking frames, both held for 0.5~s, while it moved away from the wall at no less than half its incoming speed. Collisions that did not re-flock within 5~s were counted as not re-flocked; every collision was followed for the full 5~s. For each trail, pooled over $d$, the fraction of collisions that had re-flocked by each time after contact was computed within each trial and averaged over trials, so that trials with many collisions do not dominate.

\subsection*{Shear waves, heading twists and heading coherence}
In Eq.~\ref{eq:wave}, $W\approx0$ for a standing wave, for deformation spread over several modes, or for noise. The windowed shear-wave order parameter averages the numerator and the denominator of $\eta$ and of $\Lambda$ separately over 1-s windows before forming their product. The same construction applied to the body-frame headings $\tilde\gamma_k=\gamma_k-\Theta$ detects twisted states: $\psi_q=N^{-1}\sum_k e^{i\tilde\gamma_k}e^{-i2\pi qk/N}$ with shares $p_q=|\psi_q|^2$, where $p_0$ is the squared polar order and $q^\ast$ the nonzero twist with the largest share. The heading-wave order parameter is $H=\langle p_{q^\ast}\rangle\Lambda_{q^\ast}$, with $\Lambda_{q^\ast}$ the circulation of $\psi_{q^\ast}$. The shear-wave phase $\varphi_W=\arg z$ and the heading-twist phase $\varphi_H=\arg\psi_{q^\ast}$ were unwrapped; their difference, in turns, is constant when the two are locked and steps by whole turns when they slip.

The heading autocorrelation $C(\tau)$ was computed by fast Fourier transform up to $\tau=10$~s and normalized by the number of pairs of frames at each lag. Its magnitude measures how long a caster's heading is remembered, whether or not the caster spins steadily. The coherent spin rate $\Omega$ is the slope of $\arg C(\tau)$ over $\tau\le0.5$~s. Numbers of coherent turns for headings that had not decorrelated within 10~s are lower bounds.

\subsection*{Escape experiments}
The gap was next to a corner of the enclosure. The gate was the line through the centers of two tags at the ends of the wall that held the gap. Release was the onset of motion, when the center-of-mass speed exceeded 0.05~m\,s$^{-1}$ for at least 80\% of 0.2~s. The conditions with $d=-19.3$~mm were recorded on the day after the others. During passage, the rotation rate $\omega$, smoothed over 0.1~s, was plotted against the time since the first node left divided by the passage duration and summarized by its median and interquartile range over escapes. Rotation was signed as the sense that would roll the ring along the gate line toward the gap without slipping.

The tracker reports positions in a frame fixed to the arena when all four corner tags are visible and in its camera frame otherwise. Every trial was therefore mapped by a rigid transformation into a frame defined by two corner tags visible in all videos, with its origin midway between them and its $x$ axis from one to the other. Where the two tags defining the gate were not in view, the trial was given the median gate (in the shared frame) of the five trials with the same gap side recorded closest in time. The spread of those gates was at most 2~mm, and the distance between the two anchor tags differed between the two kinds of frame by about 15~mm (2\%), which bounds the error of the transfer. The inside of the enclosure is the side of the gate line where the ring starts.

\subsection*{Motor characterization}
A powered node (PWM 250/255) was mounted on the linear rail with its caster aligned to the rail, so that its motion was one-dimensional, and recorded in two kinds of runs, each starting with the node held and then released: free runs along the rail (25 runs) and runs against a single printed spring of stiffness $k_s\approx54$~N\,m$^{-1}$ (24 runs). A pooled linear fit of acceleration against speed during free runs (speeds of at least 0.1~m\,s$^{-1}$) gave the free speed $v_0$ and the extrapolated stall acceleration $a_0$; because the rail carriage adds drag, $v_0$ is a lower bound on the free speed of the node alone. Each spring run was fitted with a one-dimensional model of the motion along the rail, with this motor line fixed, for the spring frequency $\omega_s^2=k_s/m$, the rest position of the spring and an additional damping rate; one run with a fit error above 2~mm root mean square was excluded. The stall displacement against the spring, $F_s/k_s=a_0/\omega_s^2$, the displacement at which the spring force equals the stall force, requires neither the mass nor the stiffness. It was 34.6~mm (interquartile range 32.7 to 36.5~mm), giving $F_s=1.87$~N with $k_s=54$~N\,m$^{-1}$. Viscous drag on the rail vanishes at stall and does not affect this displacement; a constant rail friction would lower it, and the spread of stall positions between runs bounds this effect at about 5\%.

\subsection*{Example images}
For Fig.~\ref{fig:behavioral_states}A, the segment shown for each behavior is the longest wall-free run of that behavior in the combination of offsets where it has the largest wall-free share of time, centered and trimmed to 1.5~s (flock, rotor), 1~s (shear wave) or 2~s (heterogeneous), or the whole run if shorter. Five video frames evenly spaced over the segment were stacked on an image of the empty arena, with earlier frames fainter. The empty arena is the per-pixel median of frames from the videos of the same parameter set, each with a disc around the ring masked out. The Casterbot was cut out of each frame with a Gaussian-mixture background model (OpenCV MOG2) trained on the empty arena; pixels darker than the background by a factor between 0.9 and 1 were labeled shadow and discarded, and the remaining foreground was cleaned by morphological opening and closing and hole filling, keeping only regions within 300 pixels of a tracked node. Each node's track was drawn by projecting its tag's camera-frame position through the fisheye calibration and colored by its caster heading, corrected for the tag offset as above and rotated into image directions.

%%%%%%%%%%%%%%%% SUPPLEMENTARY TEXT %%%%%%%%%%%%%%%

\section*{Supplementary Text}

\subsection*{Linear stability of a single node in a harmonic trap}
\paragraph{Reduction to the caster frame.}
We consider one node obeying Eqs.~\ref{eq:pos}--\ref{eq:head} with a linear, isotropic restoring force $\Fv=-k\xv$, an idealization of the four-spring trap at small displacement, with $k$ the stiffness of the trap rather than of a single spring. Because this force is unchanged by a rotation of the plane, the heading $\gamma$ drops out of the dynamics when positions are measured in the caster's frame. With $a=\xv\cdot\ev$, $b=\xv\cdot\ev^\perp$, and using $\dot{\ev}=\dot\gamma\,\ev^\perp$ and $\dot{\ev}^\perp=-\dot\gamma\,\ev$, Eqs.~\ref{eq:pos}--\ref{eq:head} become
\begin{equation}
\dot a = v_0-\mu k\,a+\dot\gamma\,(b+d),
\label{eq:sa}
\end{equation}
\begin{equation}
\dot b = \dot\gamma\,(l-a),
\label{eq:sb}
\end{equation}
\begin{equation}
I\ddot\gamma = -k\,(l\,b+d\,a)-\beta\,\dot\gamma.
\label{eq:sw}
\end{equation}
A fixed point of Eqs.~\ref{eq:sa}--\ref{eq:sw} with $\dot\gamma=0$ is a stationary node; one with $\dot\gamma\neq0$ is a uniform orbit about the trap center. Two quantities organize the results. The stall displacement $R_0=v_0/(\mu k)$ is the spring displacement at which the spring force equals the motor's stall force $v_0/\mu$. The coordinates of the wheel's contact point in the caster frame are $\mathbf{C}\cdot\ev=a-l$ along the heading and $s\equiv\mathbf{C}\cdot\ev^\perp=b+d$ across it.
 
\paragraph{Stationary state.}
Setting $\dot\gamma=0$ gives $a^\ast=R_0$ and $b^\ast=-dR_0/l$. The caster points away from the trap center, tilted from the radial direction by $\alpha=\mathrm{atan2}(d,l)$, and its thrust balances the spring load. Linearizing Eqs.~\ref{eq:sa}--\ref{eq:sw} about this state gives the characteristic polynomial $\lambda^3+c_2\lambda^2+c_1\lambda+c_0$ with
\begin{equation}
c_2=\mu k+\frac{\beta}{I},\qquad
c_1=\frac{\mu k\beta}{I}+\frac{k\,(l-R_0)(l^2+d^2)}{I\,l},\qquad
c_0=\frac{\mu k^2 l\,(l-R_0)}{I}.
\end{equation}
By the Routh--Hurwitz criterion, the state is stable if and only if $c_2,c_1,c_0>0$ and $c_2c_1>c_0$. For $R_0<l$ all of these hold: $c_2c_1-c_0$ then contains only positive terms, because the pieces that could be negative combine into $\mu k^2(l-R_0)\,d^2/(Il)\ge0$. For $R_0>l$, $c_0<0$ and one real eigenvalue is positive. The stationary state is therefore stable exactly when
\begin{equation}
R_0<l\quad\Longleftrightarrow\quad v_0<\mu k\,l,
\label{eq:sthresh}
\end{equation}
for every value of $d$, $I$ and $\beta$. Because $c_2c_1>c_0$ whenever $c_0>0$, no complex pair of eigenvalues can cross the imaginary axis while the state is otherwise stable. The stationary state therefore never undergoes a Hopf bifurcation; it loses stability when a real eigenvalue passes through zero.
 
The mechanism is clearest at $d=0$, where $a$ decouples and the displacement of the node perpendicular to its heading obeys
\begin{equation}
I\ddot b+\beta\dot b+k\,l\,(l-R_0)\,b=0.
\end{equation}
The effective stiffness has two parts. The term $-klR_0$ is destabilizing: the spring load, of magnitude $kR_0$, pushes against the heading, and a caster loaded against its heading tends to flip, like one pushed backward. The term $+kl^2$ is restoring: turning the caster about its contact point carries the swivel sideways by $l$ per radian, which swings the spring force around with the heading. The stationary state survives while the second term is larger, that is, while the stall displacement is shorter than the trail.
 
\paragraph{Orbits.}
Fixed points with $\dot\gamma\neq0$ require $a=l$ by Eq.~\ref{eq:sb}. Equations~\ref{eq:sa} and \ref{eq:sw} then give
\begin{equation}
s^2=\frac{\beta\,(v_0-\mu k l)}{k\,l}=\frac{\mu\beta}{l}\,(R_0-l),\qquad
\dot\gamma=-\frac{k\,l}{\beta}\,s,
\label{eq:sorbit}
\end{equation}
so orbits exist only for $R_0>l$, exactly where the stationary state is unstable. In the lab frame the node circles the trap center at radius $r=\sqrt{l^2+(s-d)^2}$ and rate $|\dot\gamma|=\sqrt{\mu k^2 l\,(R_0-l)/\beta}$. Geometrically, $a=l$ places the trap center on the line of the wheel's axle, at distance $|s|$ from the contact point, and the wheel rolls around a circle of radius $|s|$ at speed $v_0-\mu kl=|\dot\gamma|\,|s|$. Two features follow. First, as $R_0\to l^+$, the orbit radius tends to the radius of the stationary state, $\sqrt{l^2+d^2}$, and the rate tends to zero. The orbit is thus born at finite amplitude with vanishing frequency, rather than at vanishing amplitude with finite frequency as in a Hopf bifurcation. Second, neither the existence nor the rate of the orbits depends on $I$, and both senses, $s>0$ and $s<0$, exist for every $d$; the lateral offset changes only their radii.
 
\paragraph{Stability of the orbits and selection of handedness.}
Linearizing about an orbit gives
\begin{equation}
c_2=\mu k+\frac{\beta}{I},\qquad
c_1=\frac{k}{I}\,(\mu\beta+d\,s)+\frac{k^2l^2s^2}{\beta^2},\qquad
c_0=\frac{2k^2l^2s^2}{I\beta},
\end{equation}
\begin{equation}
c_2c_1-c_0=\frac{k}{I^2\beta^2}\Big[\beta^2(\beta+I\mu k)(\mu\beta+d\,s)-I\,k\,l^2s^2\,(\beta-I\mu k)\Big].
\label{eq:sorbstab}
\end{equation}
Because $c_2$ and $c_0$ are always positive, an orbit is stable when $c_1>0$ and $c_2c_1>c_0$, and otherwise loses stability through a complex pair. At $d=0$ both senses are stable near threshold; far above threshold, and only if $\beta>I\mu k$, the second term of Eq.~\ref{eq:sorbstab} can destabilize both. The lateral offset enters only through the product $d\,s$, whose sign distinguishes the two senses. Since $\mathrm{sign}\dot\gamma=-\mathrm{sign}s$, the orbit with $d\,s>0$ rotates with
\begin{equation}
\mathrm{sign}\dot\gamma=-\mathrm{sign}d,
\label{eq:ssign}
\end{equation}
with $d$ measured along $\ev^\perp$ and $\dot\gamma$ positive in the same rotational sense, and the lateral offset widens its stability margin. In the image axes used throughout (Materials and Methods), $\ev^\perp$ points to the right of the heading and positive rates are clockwise as seen from above, so a node with the standard caster ($d>0$) is predicted to orbit counterclockwise as seen from above, as observed in 32 of the 34 releases that lasted at least 2~s, judged from the last 2~s of each (Fig.~\ref{fig:1n2d}D); with the mirrored caster it orbited clockwise in 25 of 28 (Fig.~\ref{fig:1n2d}F). The orbit with $d\,s<0$ has its margin reduced. In the limit of small caster inertia, both stability conditions reduce at leading order to $\mu\beta+d\,s>0$, so the opposing orbit is unstable when
\begin{equation}
|d|\,|s|>\mu\beta
\quad\Longleftrightarrow\quad
\left(\frac{d}{l}\right)^{2}\left(\frac{v_0}{\mu k l}-1\right)>\frac{\mu\beta}{l^2}.
\label{eq:sselect}
\end{equation}
Near threshold $|s|\to0$, so the condition fails and both senses are stable for any $d$. The opposing orbit is lost only above a drive that increases as $|d|$ decreases. The condition depends on the lateral offset through $d/l$, but also on the drive and the damping measured relative to the trail, so even for a single node the two offsets are not interchangeable through their ratio.
 
Where both orbits are stable, the lateral offset still breaks the mirror symmetry of Eqs.~\ref{eq:sa}--\ref{eq:sw}, which at $d=0$ are invariant under $(b,\dot\gamma)\to(-b,-\dot\gamma)$, so the two basins of attraction are generically unequal. We integrated Eqs.~\ref{eq:pos}--\ref{eq:head} from 200 random releases in each of 24 parameter sets drawn at random ($R_0/l$ from 1.1 to 3, $d/l$ from 0.05 to 1.5, $\mu\beta/l^2$ from 0.1 to 10, $I\mu k/\beta$ from 0.02 to 1). Draws in which the favored orbit was unstable, or which would have required more than $6\times10^4$ integration steps, were discarded and redrawn. Each release started at rest ($\dot\gamma=0$), with a uniformly random heading and a position uniform in a disc of 1.5 times the radius of the stationary state, and was integrated with a fourth-order Runge--Kutta scheme at a step of 0.04 times the shortest time scale ($I/\beta$, $1/\mu k$, $1/|\dot\gamma^\ast|$ and $\sqrt{I/kl^2}$, with $\dot\gamma^\ast$ the rate of the favored orbit) for 40 times the longest of $I/\beta$, $1/\mu k$ and $1/|\dot\gamma^\ast|$. Its final sense is the sign of the mean $\dot\gamma$ over the last 20\% of the run, counted when its magnitude exceeded 10\% of $|\dot\gamma^\ast|$. The orbit obeying Eq.~\ref{eq:ssign} took the majority of releases in all 14 sets in which both orbits were stable, and at least 99\% of releases in the 10 sets in which the opposing orbit was unstable. The one exception, a single release, was a slow transient that reached the favored orbit when integrated six times longer.
 
\paragraph{Assumptions.}
The analysis treats Eqs.~\ref{eq:pos}--\ref{eq:head} as printed: a linear, isotropic trap, rolling without slip, no translational mass of the node, no static friction in the swivel or motor, and no noise. It uses no fitted parameters, and its implications for the Casterbot are qualitative. Adding translational inertia to Eq.~\ref{eq:pos} raises the dimension of the problem and could change the character of the onset, so the analysis would have to be repeated for that model.

%%%%%%%%%%%%%%%% SUPPLEMENTARY FIGURES %%%%%%%%%%%%%%%
\begin{figure} % Do not use \begin{figure*}
	\centering
	\includegraphics[width=1\textwidth]{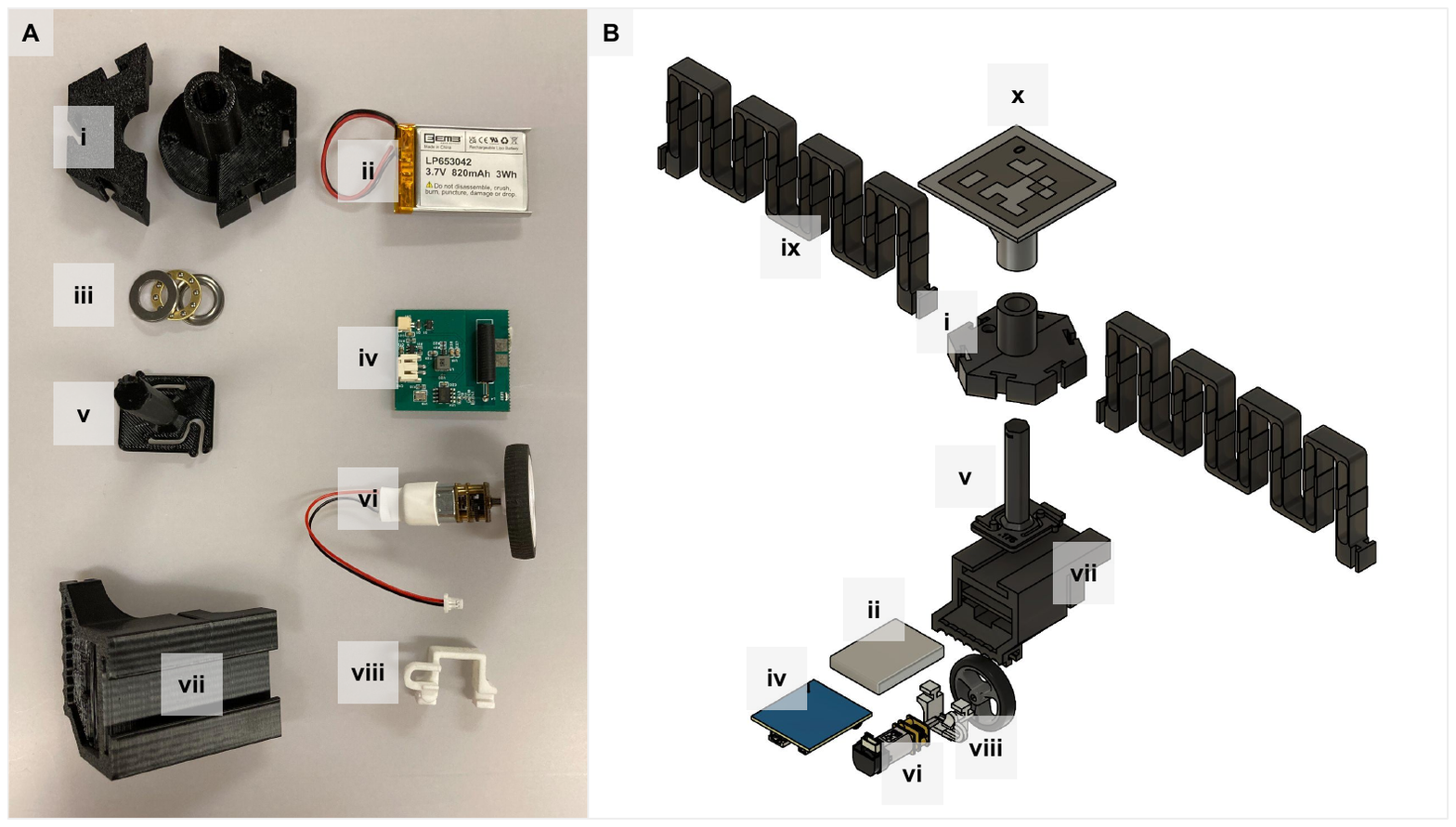}
	\caption{\textbf{Detailed view of the node hardware}
		(\textbf{A}}) An image of each component. (\textbf{B}) An exploded view of a CAD rendering of a node showing the relative placement of each component. The elements of each node are (\textbf{i}) the 3D-printed base which contains the swivel axis. This component is separated into two sub components which make its easy to assemble larger lattices out of sub modules. (\textbf{ii}) lithium-ion battery. (\textbf{iii}) 10 mm thrust bearing. (\textbf{iv}) Custom control board consisting of battery charger, drive MOSFET and a 433 MHz OOK receiver module. (\textbf{v}) 3D-printed post that rotates within the base and has flexures that mate with indents in the caster to adjust $d$. (\textbf{vi}) Gear-motor and wheel with rubber tire. (\textbf{vii}) 3D-printed caster. Mates with the post, holds battery and circuit board and has indents for the motor amount which adjust $l$.  (\textbf{viii}) 3D-printed motor mount bracket. (\textbf{ix}) 3D-printed planar-flexure spring with tabs that mate into the base. (\textbf{x} 3D-printed AprilTag that mates rigidly with the post.
	\label{fig:sup_hardware}
\end{figure}

%%%%%%%%%%%%%%%% SUPPLEMENTARY TABLES %%%%%%%%%%%%%%%

% Tables are numbered in the order they are first cited in the main text.
\begin{table}
	\centering
	\caption{\textbf{Sensitivity of the behavioral classification to its threshold.} Change in the fraction of time spent in each behavior, over the 16 combinations of trail and lateral offset, when the threshold $c$ is moved from 0.5 to 0.4 or 0.6 (165 trials). The largest changes are the maxima over both thresholds.}
	\label{tab:classifier_sensitivity}
	\begin{tabular}{lcc}
		\hline
		 Measure & $c=0.4$ & $c=0.6$\\
		\hline
		Median change in a behavior's fraction & 0.004 & 0.005\\
		Combinations whose dominant behavior changed & 0 of 16 & 2 of 16\\
		\hline
		Largest change, flock & \multicolumn{2}{c}{0.18}\\
		Largest change, rotor & \multicolumn{2}{c}{0.05}\\
		Largest change, shear wave & \multicolumn{2}{c}{0.22}\\
		Largest change, heterogeneous & \multicolumn{2}{c}{0.27}\\
		\hline
	\end{tabular}
\end{table}

\begin{table}
	\centering
	\caption{\textbf{Measured properties of the nodes and springs.} Values used in the text. Sources: weighed, measured on the linear rail (Supplementary Methods), or set by the design.}
	\label{tab:node_params}
	\begin{tabular}{llll}
		\hline
		Property & Value & Unit & Source\\
		\hline
		Node mass $m$ & 0.133 & kg & weighed\\
		Wheel diameter & 32 & mm & design\\
		Free speed $v_0$ & 0.439 & m\,s$^{-1}$ & rail, free runs (lower bound)\\
		Stall force $F_s$ & 1.87 & N & rail, runs against a spring\\
		Spring stiffness $k_s$ & 54 & N\,m$^{-1}$ & measured\\
		Spring rest length $s_0$ & 153 & mm & design\\
		Bumper radius & 64 & mm & design\\
		\hline
	\end{tabular}
\end{table}

%%%%%%%%%%% CAPTIONS FOR OTHER SUPPLEMENTARY FILES %%%%%%%%%%%

\clearpage % Clear all remaining figures and tables then start a new page

\paragraph{Caption for Movie S1.}
\textbf{Casterbot, a robophysical analog of a placozoan.}
Introduces the analogy between \textit{T.~adhaerens}, which walks on force-responsive cilia embedded in an elastic sheet, and a spring-connected network of motorized caster wheels (Fig.~\ref{fig:overview}). Shows the basic mechanism of each node, a caster that reorients in response to forces on its base with tunable trail $l$ and lateral offset $d$, and a 37-node Casterbot moving outdoors. Recorded at 180~frames\,s$^{-1}$ and played back in real time.

\paragraph{Caption for Movie S2.}
\textbf{A single node in an elastic trap.}
Overhead video of a powered node held by its base in the elastic trap and released by hand from different positions and headings at a fixed motor command (Fig.~\ref{fig:1n2d}). With $d=0$, the node settles onto sustained orbits of either sense; with a lateral offset ($|d|=19.3$~mm), it orbits in a single sense set by the sign of $d$. Recorded at 180~frames\,s$^{-1}$ and played back in real time.

\paragraph{Caption for Movie S3.}
\textbf{Collective behaviors of a freely moving six-node ring.}
Overhead video of the ring in the 1.22-m arena at a fixed motor command, showing a flock, which translates with its casters aligned; a rotor, which spins in place as a rigid body; and a shear wave, in which a deformation travels around the ring together with a twist in the caster headings (Figs.~\ref{fig:behavioral_states} and \ref{fig:strain_wave}). Recorded at 180~frames\,s$^{-1}$ and played back in real time.

\paragraph{Caption for Movie S4.}
\textbf{Escape through a narrow gap.}
Overhead video of escape trials with $d=0$, each starting from a flock moving toward the wall that holds the 200-mm gap (Fig.~\ref{fig:escape}). With $l=20$~mm, the ring escapes reliably, passing through the gap one node at a time; with $l=10$~mm, it fails more often, ending stuck against the wall or in the rotor state. Recorded at 180~frames\,s$^{-1}$ and played back in real time.

\paragraph{Caption for Movie S5.}
\textbf{Terrain and Modularity.}
Video of the Casterbot in different topologies navigating a range of indoor and outdoor terrains. Recorded at 180~frames\,s$^{-1}$ and played back in real time.

%%%%%%%%%%%%%%%% SUPPLEMENTARY REFERENCES %%%%%%%%%%%%%%%

% Do NOT include a reference list in the supplement.
% All references must be in a single list at the end of the main text.
% The copyeditors will ensure that the correct reference list appears with each version of the paper
% (print, HTML, PDF, mobile app, metadata for bibliographic databases etc.)

\end{document}